\documentclass[AMA,STIX1COL]{WileyNJD-v2}

\articletype{Research Article}%

\usepackage[english]{babel}
\usepackage{arydshln}
\usepackage{amsmath}
\usepackage{graphicx}
\usepackage{statmath}
\usepackage{amsthm}
\usepackage{mathtools}

\usepackage{float}
\usepackage{ulem}
\usepackage{enumitem}
\usepackage{hyperref}
\usepackage{caption}
\usepackage{setspace}
\usepackage{lscape}
\usepackage{booktabs}
\definecolor{ForestGreen}{RGB}{34,139,34}
\usepackage{multirow}
\usepackage{threeparttable}
\usepackage{algorithm}
\usepackage{algpseudocode}
\usepackage{array}
\usepackage[table]{xcolor}
\definecolor{headergray}{gray}{0.94}
\definecolor{rowgray}{gray}{0.94}
\definecolor{gridgray}{gray}{0.8}
\usepackage{longtable}
\usepackage{geometry}
\usepackage{colortbl}

\begin{document}

\title{Weighted Composite Endpoint (WCE) Approach for Time-to-Event Hierarchical Endpoints in the Presence of non-Informative Censoring}

\author[1,3]{Caroline Falvey, MB}

\author[1,3]{Huiman Barnhart, PhD*}

\author[2]{Sarah Rathwell, MSc}

\author[2]{Jeffrey Bakal, PhD}

\author[1,3]{Yuliya Lokhnygina, PhD}

\author[2]{Cynthia Westerhout, PhD}

\authormark{Caroline Falvey \textsc{et al}}

\address[1]{\orgdiv{Department of Biostatistics and Bioinformatics}, \orgname{Duke University}, \orgaddress{\city{Durham}, \state{North Carolina}, \country{USA}}}
\address[2]{\orgdiv{Canadian VIGOUR Centre} \orgname{University of Alberta}, \orgaddress{\city{Edmonton}, \state{Alberta}, \country{Canada}}}
\address[3]{\orgdiv{Duke Clinical Research Institute} \orgname{Duke University Medical Center}, \orgaddress{\city{Durham}, \state{North Carolina}, \country{USA}}}

\corres{*\email{huiman.barnhart@duke.edu}}

\presentaddress{2424 Erwin Rd, Durham, NC 27705}

\abstract{
The use of composite endpoints to estimate treatment efficacy in clinical trials is common, as it provides a way to capture the overall treatment effect across multiple relevant clinical outcomes. Approaches based on ordinally rank endpoints, such as win statistics, do not always utilize all events occurring in a patient’s clinical course, nor account for relative magnitude of the importance between these endpoints. In contrast, the weighted composite endpoint (WCE) for time-to-event endpoints incorporates all event timings and relative magnitude on the importance between these events via weights within a weighted-survival framework. While the existing WCE approach is visually appealing as it resembles Kaplan-Meier curves, it is empirically based without underlying theoretical model and its estimation requires all subjects to have complete follow-up. We propose a theoretical event-weighted survival as the base for the WCE approach and extend current WCE estimation approach to incorporate censoring, broadening the applicability and interpretability of the WCE. In-depth simulation studies were conducted to evaluate the performance of the proposed approach, and clinical trial data was used for illustration.
}

\maketitle

\section{Introduction}
In clinical trials, the selection of the appropriate primary endpoint is paramount to the design of the trial and determination of treatment efficacy. While straightforward to interpret, utilizing a singular endpoint often fails to capture patients’ full clinical course or the complete therapeutic benefit of a new treatment given the fact that a single endpoint often disregards concurrent and/or recurrent events. As such, in contemporary cardiovascular clinical trials, the primary outcome is often reflected as a composite of Major Adverse Cardiac Events (MACE), capturing various events, typically including events such as death, myocardial infarction, heart failure, and revascularization (Armstrong \& Westerhout, 2017\cite{RN19}; Bosco et al., 2021\cite{RN8}).In many cases, incorporating multiple event types allows for a more nuanced assessment of treatment efficacy over the course of a trial period. The approaches include time to first event, win ratio, and the weighted methods presented here. 

The simplest approach is time-to-first event approach, which typically utilize a composite endpoint of fatal and non-fatal events. However, this approach treats various types of events with equal importance and does not account for any events that occur beyond the first event. In practice, the events contributing to the analysis are often dominated by the less severe events that tend to occur earlier in the patient’s clinical course (Nabipoor et al., 2023\cite{RN12}). Clinical investigators have recognized the shortcomings of time-to-first event analyses by applying various post-hoc approaches, such as meta-analyses, ordinal logistic models, and weighted net clinical outcome (Ahmad et al., 2015\cite{RN1}; Armstrong et al., 2011\cite{RN4}; Califf et al., 1990\cite{RN10}).

Newer analytic approaches, such as the win ratio (Pocock et al., 2012\cite{RN14}) have addressed these limitations by using ordinal ranking of endpoints to assess the treatment effect on multiple endpoints. In this framework, all pairs of patients in the treatment and control arms are compared on the most clinically important endpoint first to determine a win or a loss, with tied pairs evaluated on successively lower-ranked endpoints. The treatment effect is then summarized by the ratio of wins to losses, where a value greater than one favors the treatment.

Although the win ratio accounts for differences in clinical importance between outcomes, only the highest-priority event that distinguishes a pair of patients contributes to the number of wins or number of losses. Consequently, lower-priority events contribute to the estimated win ratio only when higher-priority events are tied, meaning that recurrent events or earlier, nonfatal events may be disregarded. As a result, treatment comparisons may be heavily influenced by the ordering of endpoints and may not fully reflect the total burden of disease experienced by patients (Butler et al., 2024\cite{RN9}). Therefore, not using all event occurrences in the win-ratio approach may result in conclusions that are contradictory to intuition. These limitations apply to other win statistics such as win odds, net benefit and the desirability of outcome ranking (DOOR) for hierarchical endpoints (Barnhart, 2025\cite{RN21}).

The weighted composite endpoint (WCE), originally proposed by Armstrong et al. (2011)\cite{RN4}, is based on standard survival methodology and incorporates weighted events based on clinical perspective or patient preference (Bakal, Roe, et al., 2015\cite{RN5}; Bakal, Westerhout, et al., 2015\cite{RN5}; Stafinski et al., 2015\cite{RN24}). This approach accounts for all events, event times, and relative importance among events by calculating event-weighted survival multiplicatively. As a result, the WCE approach utilizes all events that occur during a patient’s clinical course, yielding a more comprehensive summary of treatment effect when compared to other approaches on time-to-event hierarchical endpoints. Further, by utilizing event-specific weights derived from clinical perspective and patient preference, the WCE approach can mitigate the influence of large differences in lower-priority events between treatment groups. This method also yields an intuitive visualization analogous to a Kaplan-Meier survival curve, where weighted survival may be interpreted as freedom from cumulative damage. 

However, the current WCE method has not been widely adopted due to several major limitations. First, it remains empirically based without a formally specified underlying theoretical event-weighted survival or any underlying model, which hinders the potential validity of the approach (Ozga \& Rauch, 2022\cite{RN13}). Second, the existing estimation approach does not appropriately account for incomplete follow-up. The WCE methodology was originally developed for short-term outcomes, a hallmark of early ST-segment elevation myocardial infarction (STEMI) trials; however, contemporary trials are increasingly of longer duration and, as such, are more susceptible to censoring.  Although the current empirical WCE estimator can be calculated using observed event histories in the presence of censoring, it implicitly assumes that censored subjects remain event-free after their last observed event. This is equivalent to carrying forward each subject's last observed event-weighted survival through the remainder of follow-up. Because subjects remaining under observation may continue to experience events, this approach systematically overestimates group-level event-weighted survival and consequently underestimates the cumulative weighted burden of disease. This bias can accumulate over time and become particularly problematic in clinical trials with longer follow-up, staggered enrollment, and patient withdrawal. Extending the WCE estimation framework to accommodate non-informative censoring broadens its applicability to clinical trials with incomplete follow-up and provides a foundation for further methodological development.

In this work, we extend the existing WCE framework by establishing a theoretical event-weighted survival function and developing an estimator that accommodates non-informative censoring. The proposed estimator builds upon the individual-level weighted survival framework of Nabipoor et al. (2023)\cite{RN12}, extending its application to settings with incomplete follow-up. We additionally extend the delta-method variance estimator from Nabipoor et al. (2023)\cite{RN12} to incorporate the contributions of censored subjects and their covariance with other subjects. Through extensive simulation studies, we evaluate the bias and precision of the proposed event-weighted survival estimator, as well as the performance of the associated variance estimator, under varying censoring rates, sample sizes, follow-up durations, and event-time distributions. Finally, we illustrate the proposed methodology using data from the TRILOGY-ACS clinical trial.

\section{Proposed Event-Weighted Survival and its Estimation Accounting for Censoring}

For a randomized trial with two treatment groups, we want to assess treatment effect based on the $K$ different types of events occurring or re-occurring over a pre-specified time horizon, $S$. The $K$ types of events are ordered from the most important to the least important with pre-specified weights, $w_1=1 \ge w_2\ge\cdots \ge w_k \ge \cdots \ge w_K > 0$, for $K$ different types of events to quantify the relative magnitudes between these event types with weight 1 for death event or the most severe event. These pre-specified weights are assumed to be known outside the trial that may come from Delphi panel with a small group of clinical experts or from patient preference study (Reed et al., 2024\cite{RN15}; Roe et al., 2012\cite{RN16}). Methods for specifying the weights have been discussed from both the provider and patient perspective (Armstrong et al., 2011\cite{RN4}; Stafinski et al., 2015\cite{RN24}). We will assume that subsequent events are independent of the prior events occurring for the same subject.

\subsection{Existing WCE Approach without Censoring}
The existing WCE approach assigns each subject a starting survival of 1. Empirically, his or her event-weighted survival is reduced multiplicatively by  $(1-w_k )$ at the time of the $k^{th}$ type of event. Consider a subject had a MI at year 1, a heart failure (HF) at year 3, another HF at year 3, a stroke at year 4, and then died at 4.5 years.  If the relative weights are death=1, stroke=0.8, HF=0.3 and MI=0.2, then event-weighted survival starts at 1.0, is reduced to 0.8 at year 1 (due to damage of 0.2 due to MI), then is reduced to 0.56 (i.e., 0.8*(1-0.3)) at year 2 (due to damage of 0.3 due to HF), then to 0.078 due to stroke at year 4, and then 0 due to death at year 4.5.

\begin{figure}[h]
    \centering    \includegraphics[width=0.85\textwidth]{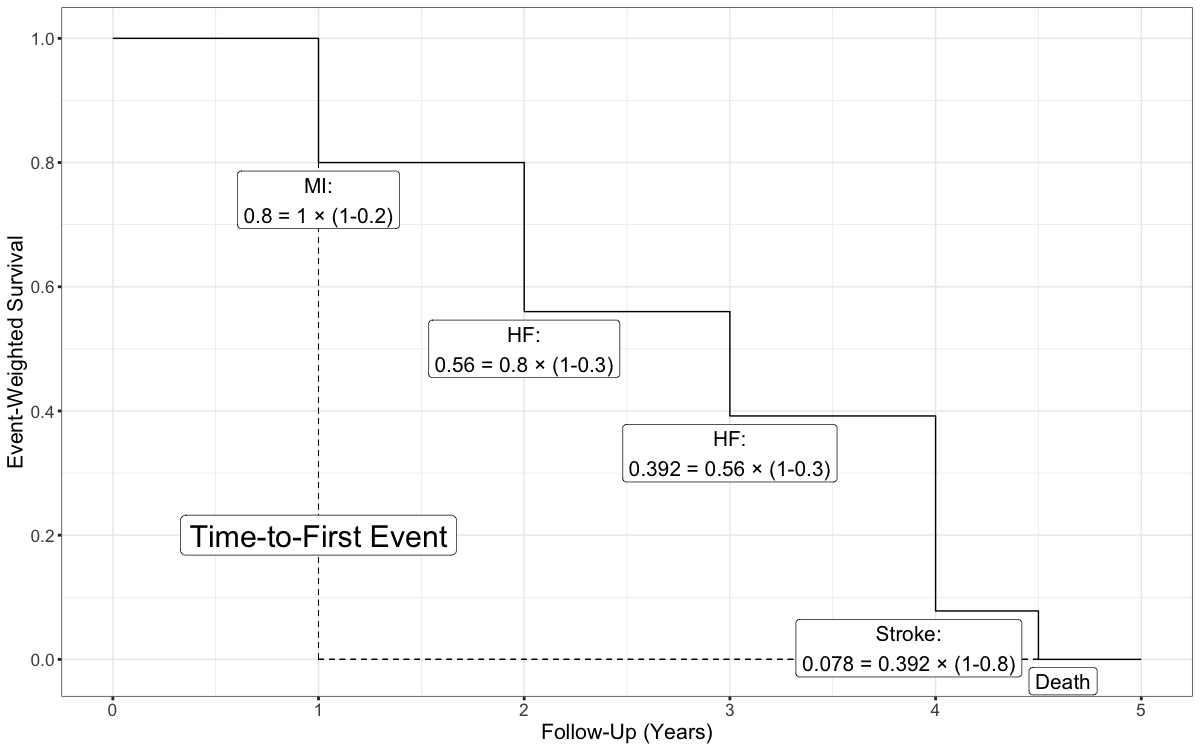}
    \captionsetup{ singlelinecheck=off} %
    \caption{Example event-weighted survival given multiple clinical events in a single subject}
    \label{fig: Fig1}
\end{figure}

To write this mathematically, let $t_0  = 0 < t_1  < ...< t_j  < ...< t_J$ be the finite set of $J$ distinct observed event times and a denotes the treatment group (e.g., $a= 0$ for control group and 1 for treatment group).

Let $E_{aijk}$ represent the binary indicator that event type k occurs at distinct time $t_j$ for subject $i$ in group $a$, where $E_{aijk}=(E_{aij1},\dots,E_{aijk},\dots,E_{aijK} )^\top$  and $E_{aijk}=1$ if event $k$ occurs at time $t_j$ for this subject and is equal to 0 otherwise. Then, we define:
$$\omega_{aij} \coloneq W^\top E_{aij} = \sum^K_{k=1}w_k E_{aijk}$$
where $\omega_{aij}$ denotes the damage to life that occurs for the subject $i$ in treatment group $a$ at time $t_j$. We assume that events experienced by patient $i$ are independent of events occurring in all other patients as well as of prior events experienced by the same patient. When no censoring occurs, the event-weighted survival function for a given patient is written as in Nabipoor et al. (2023)\cite{RN12}: 
\begin{equation}
    \hat{S}_{ai}(t) = \prod_{j:t_j\le t}\left(1-\omega_{aij}\right)
\end{equation}
Using this definition, the empirical group weighed survival curve estimate under no censoring can be calculated as:

$$\hat{S}_a(t) = \frac{1}{n_a} \sum_{i=1}^{n_a} \hat{S}_{ai}(t)$$

\noindent where $n_a$ denotes sample size in treatment group $a$. Per Nabipoor et al. (2023)\cite{RN12}, define $d_{aj} = \sum_{i=1}^{n_a} (\hat{S}_{ai}(t_{j-1}) - \hat{S}_{ai}(t_j))$ and $n_{aj} = \sum_{i=1}^{n_a} \hat{S}_{ai}(t_{j-1})$ , representing the number of ``death-equivalent events'' and the ``weighted number of patients at risk'' at time $t_j$ in treatment group $a$, respectively. Therefore, the empirical group weighed survival curve under no censoring can be re-written as:

\begin{equation}
\hat{S}_a(t) = \frac{1}{n_a} \sum_{i=1}^{n_a} \hat{S}_{ai}(t) = \frac{1}{n_a} \sum_{i=1}^{n_a} \prod_{j: t_j \le t} (1 - \omega_{aij}) = \prod_{j: t_j \le t} \left(1 - \frac{d_{aj}}{n_{aj}}\right) \tag{2}
\end{equation}

Thus, the empirical group event-weighted survival function has Kaplan-Meier form; however, numbers of “death-equivalent events” and “at risk” are not integers due to the weights. Of note, this empirical group event-weighted survival curve is equivalent to the traditional Kaplan-Meier estimate when only one type of event, such as death, is considered. To visualize the advantage of the event-weighted survival, consider the following toy example where there are 5 subjects in the active group and 5 subjects in the control group who had complete follow-up with 36 months. The event occurrences of the 10 subjects are depicted in Figure 2 with the time to first event Kaplan-Meier curves and the event-weighted survival curves depicted in Figure 3. Because there were many events that occurred early in the control group, time-to-first event approach emphasized these early occurrences and indicates that control group is substantially worse than the active group. In contrast, the WCE approach uses all events with event weights of death=1, HF=0.3, and MI=0.2, thus dampening the contribution of non-death events. This resulted in the event-weighted survival curves that are closer together than the time-to-first event curves. While WCE approach still shows that active group is better than the control group, the effect is smaller than the effect from time-to-first event analysis. 

\begin{figure}[h]
    \centering    \includegraphics[width=0.75\textwidth]{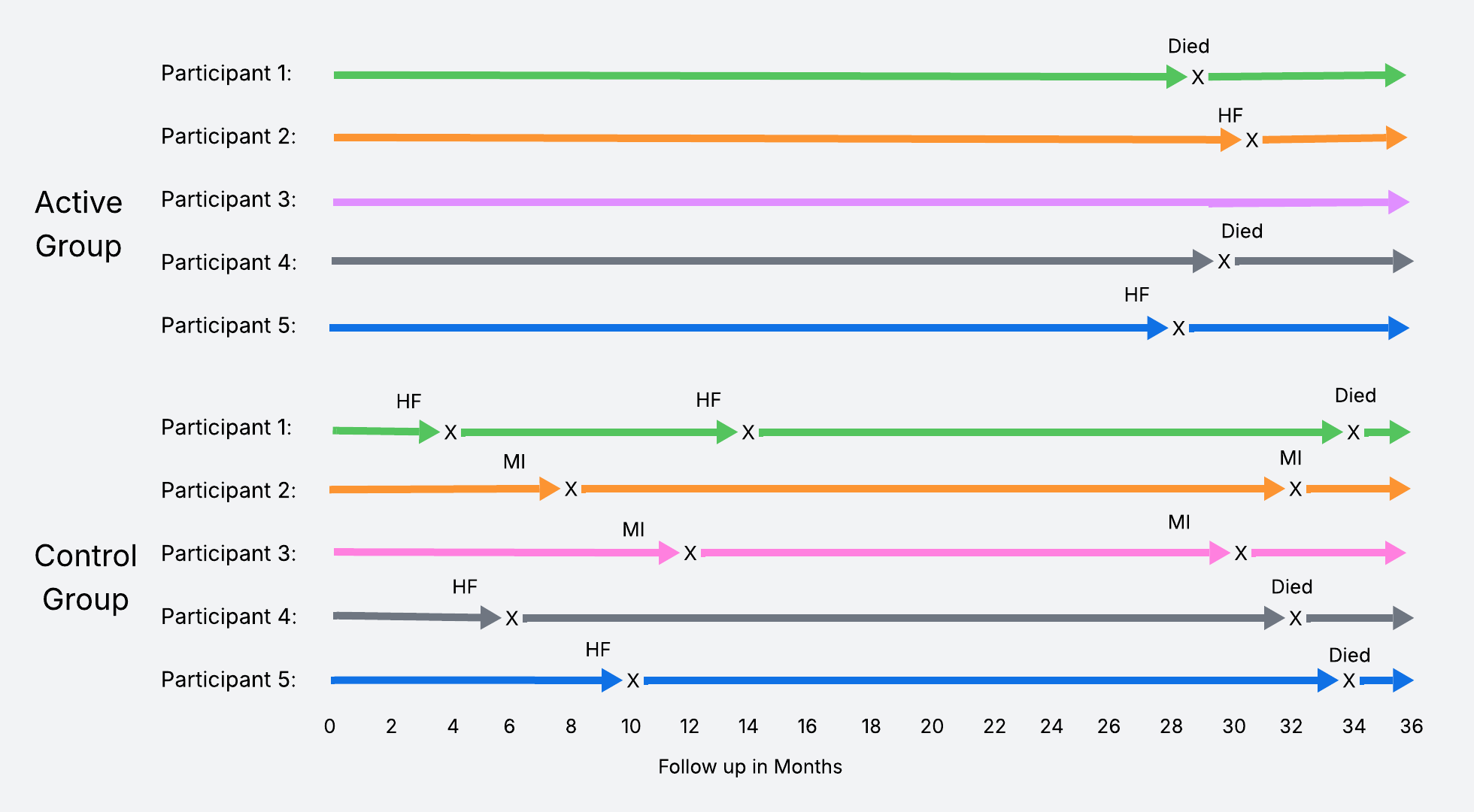}
    \captionsetup{ singlelinecheck=off} %
    \caption{Clinical events for extreme case hypothetical trial}
    \label{fig: Fig2}
\end{figure}

\begin{figure}[h]
    \centering    \includegraphics[width=0.85\textwidth]{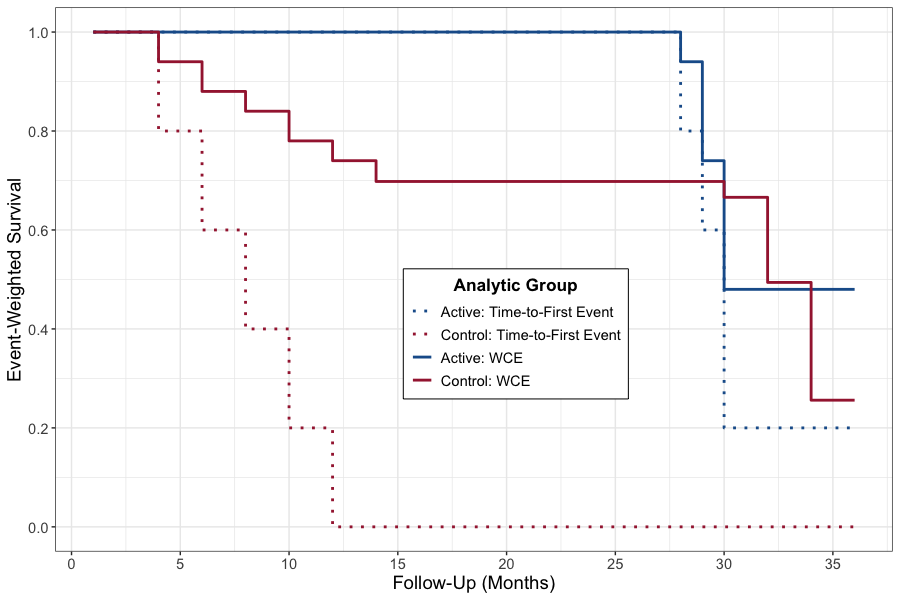}
    \captionsetup{ singlelinecheck=off} %
    \caption{Comparison of WCE and time-to-first event analyses for events in Figure 2}
    \label{fig: Fig3}
\end{figure}

\subsection{Proposed Theoretical Event-weighted Survival Function}

The group event-weighted survival in (2) is an empirical quantity without any theoretical base. To put theoretical model behind such quantity, we provide the following framework. For a subject $i$ in group $a$, define quality of life at time $t$ as:

$$
S_{ai}(t) = \prod_{u \le t} (1 - \omega_{ai}(u))
$$

\noindent where

$$
\omega_{ai}(u) = \sum_{k=1}^{K} w_k E_{aik}(u)
$$

\noindent and $E_{aik}(u)$ is the indicator variable for event $k$ occurring at time $u$ for subject $i$ in group $a$. Let $p_{ak}(t)$ be the probability of $k^{th}$ event occurrence at time $t$ in group $a$ conditional on the fact that a patient has not yet experienced a terminal event prior to time $t$. There are $K + 1$ potential states at any time $t$: event of type $k$, $k = 1, \dots, K$, and no event. We assume that occurrence of these $K + 1$ states follow a multinomial distribution with event probabilities $(p_{a1}(t), \dots, p_{aK}(t), 1 - \sum_{k=1}^{K} p_{ak}(t))$ where $1 - \sum_{k=1}^{K} p_{ak}(t)$ is the probability of no event. We propose the theoretical event-weighted survival function that quantifies average quality of life trajectory in group $a$:

\begin{equation}
S_a(t) = E[S_{ai}(t)] = E\left[\prod_{u \le t} (1 - \omega_{ai}(u))\right] = E\left[\prod_{u \le t} \left(1 - \sum_{k=1}^{K} w_k E_{aik}(u)\right)\right] \tag{3}
\end{equation}

\noindent Because we assume that for each subject event occurrences at $u$ and $u'$ are independent for any $u, u'$:

$$
\begin{aligned}
E[S_{ai}(t)] &= E\left[\prod_{u \le t} \left(1 - \sum_{k=1}^{K} w_k E_{aik}(u)\right)\right] \\
&= \prod_{u \le t} \left(1 - \sum_{k=1}^{K} w_k E(E_{aik}(u))\right) = \prod_{u \le t} \left(1 - \sum_{k=1}^{K} w_k p_{ak}(u)\right).
\end{aligned}
$$

\noindent This quantity can be estimated using a sample mean:

$$
\hat{S}_a(t) = \frac{1}{n_a} \sum_{i=1}^{n_a} S_{ai}(t) = \frac{1}{n_a} \sum_{i=1}^{n_a} \prod_{j: t_j \le t} (1 - \omega_{ai}(t_j)) = \prod_{j: t_j \le t} \left(1 - \frac{d_{aj}}{n_{aj}}\right)
$$

where the time unit is assumed to be discrete (e.g., day). Of note, we assume that for each patient, only one event can occur per discrete time unit. If multiple events occur on the same day, then $S_a(t)$ will not be impacted. Since multiplication is commutative, the theoretical event-weighted survival will be the same on day $t_{j+1}$ regardless of whether event $k$ or event $k'$ occurs first on day $t_j$. However, it must be noted that in practice, if multiple events occur on the same day for the same patient, one must use a finer time gradient than days (e.g., hours, minutes) since the existing R package cannot handle events occurring for the same patient within the same time unit. While the word "survival" is used for the function expressed in (3), it is nonliteral, and the function may not correspond to an actual survival function.

Consider a simple case where the most severe event is death and the occurrence of an event is independent of prior events. Let $F_{a1}(t)$ be the cumulative distribution function of time to death with $S_{a1}(t) = 1 - F_{a1}(t)$ and $g_{ak}(t)$ be the probability function of the $k^{th}$ event at time $t$. Because $p_{ak}(t)$ is a conditional probability of having $k^{th}$ type of event at time $t$ conditional on survival up to time $t$, we have

\begin{equation}
p_{ak}(t) = \frac{g_{ak}(t)}{S_{a1}(t^-)}, k = 1, \dots, K \tag{4}
\end{equation}

where $t^-$ denotes the time point immediately prior to time $t$.

\subsection{Proposed Estimator of Event-weighted Survival Function in the Presence of non-Informative Censoring}

With this theoretical basis, we have shown that the empirical event-weighted survival function in (2) is an estimator for the underlying event-weighted survival function in (3) when there is no censoring. We propose the following method for estimating $S_a (t)$ for data in the presence of censoring. As above, suppose we have a finite set of $J$ distinct observed event times with $t_0  = 0 < t_1  < \cdots < t_j  < \cdots < t_J$.

When censoring is present, we define the new $\omega_{aij}$ as:

\begin{equation}
\omega_{aij} := \begin{cases} 
\displaystyle\sum_{k=1}^{K} w_k E_{aijk} & \text{if subject } i \text{ is at risk by } t_j \\
\displaystyle\sum_{k=1}^{K} w_k \hat{p}_{ajk} & \text{if subject } i \text{ is censored at or prior to } t_j
\end{cases} \tag{5}
\end{equation}

\noindent where $\hat{p}_{ajk}$ denotes the estimated proportion of patients who experience the event $k$ at time $t_j$ among $n_{aj}^*$ patients who are alive and not censored by time $t_j$ in group $a$. Let $e_{ajk}$ be the total number of subjects who experience event $k$ at time $t_j$ in group $a$, specifically, $e_{ajk} = \sum_{i=1}^{n_{aj}^*} E_{aijk}$.

Therefore, we have that $\hat{p}_{ajk} = \frac{e_{ajk}}{n_{aj}^*}$. Under non-informative censoring, subjects who are censored before $t_j$ are assumed to have the same conditional distribution of subsequent event occurrences as subjects who remain under observation and at risk at $t_j$. Because future event occurrences are unobserved for censored subjects, their contributions to the event-weighted survival estimate cannot be calculated directly. We therefore estimate the expected contribution from these subjects using the observed event probabilities among subjects who remain at risk, which allows the estimator to account for the expected contribution of censored subjects without assuming that they remain event-free following censoring. Therefore, we substitute $E_{aijk}$ with $\hat{p}_{ajk}$ if censoring occurs.

As in the uncensored case, $\omega_{aij}$ is either estimated or actual damage to life due to the occurrence of one or more of $K$ types of events at time $t_j$ for subject $i$ in group $a$, depending on whether the subject is censored or not. The proposed estimate of weighted survival for subject $i$ in group $a$ under censoring is then:

$$
\hat{S}_{ai}(t) = \prod_{j: t_j \le t} (1 - \omega_{aij})
$$

We again define $d_{aj} = \sum_{i=1}^{n_a} (\hat{S}_{ai}(t_{j-1}) - \hat{S}_{ai}(t_j))$ and $n_{aj} = \sum_{i=1}^{n_a} \hat{S}_{ai}(t_{j-1})$ with the proposed survival estimates. Then the estimated weighed survival curve for group $a$ under censoring can also be written in a Kaplan-Meier-like form:

\begin{equation}
\hat{S}_a(t) = \frac{1}{n_a} \sum_{i=1}^{n_a} \hat{S}_{ai}(t) = \frac{1}{n_a} \sum_{i=1}^{n_a} \prod_{j: t_j \le t} (1 - \omega_{aij}) = \prod_{j: t_j \le t} \left(1 - \frac{d_{aj}}{n_{aj}}\right) \tag{6}
\end{equation}

This estimated weighted survival curve reduces to (2) under no censoring and is also equivalent to the traditional Kaplan Meier estimate when only a single event with a weight of one, such as death, is considered. Note that $\omega_{aij}$ is an unbiased estimator of $\sum_{k=1}^{K} w_k p_{ak}(t)$, so $\hat{S}_a(t)$ is a consistent estimator of the theoretical event-weighted survival expressed in (3).

\subsection{Variance Estimation of the Proposed Event-weighted Survival}

The variance of the proposed event-weighted survival function in (5), $Var(\hat{S}_a(t))$ is needed to calculate an approximate $(1 - \alpha)\%$ confidence bands for the estimated event-weighted survival function $\hat{S}_a(t)$. To quantify uncertainty in the proposed event-weighted survival estimator, we extend the delta-method variance estimator developed by Nabipoor et al. (2023)\cite{RN12} to accommodate censoring. In the absence of censoring, the proposed variance expression reduces to the original formulation. When censoring is present, additional covariance terms arise because the estimated contributions of censored subjects depend on event probabilities estimated from subjects remaining at risk. We incorporate these additional terms into the variance calculation, extending the existing variance framework to the censored setting.

Let $\boldsymbol{P}_{aj} = (p_{aj1}, \dots, p_{ajK})^{\top}$ be the vector probabilities of the $K$ types of events that can happen to subject $i$ in group $a$ at time $t_j$, $\boldsymbol{E}_{aijk} = (E_{aij1}, \dots ,E_{aijK})^{\top}$ represent the vector of binary indicators that event type $k$ occurs at distinct time $t_j$ for subject $i$ in group $a$, and $\widehat{\boldsymbol{P}}_{aj} = (\hat{p}_{aj1}, \dots, \hat{p}_{ajK})^{\top}$ be the vector estimated probabilities for $\boldsymbol{P}_{aj}$. Therefore, under multinomial distribution, we have:

$$
E(\boldsymbol{E}_{aij}) = \boldsymbol{P}_{aj} = E(\widehat{\boldsymbol{P}}_{aj})
$$

\noindent and

$$
\begin{aligned}
Var(\boldsymbol{E}_{aij}) &= diag(\boldsymbol{P}_{aj}) - \boldsymbol{P}_{aj}\boldsymbol{P}_{aj}^{\top} \\
Var(\widehat{\boldsymbol{P}}_{aj}) &= \frac{diag(\boldsymbol{P}_{aj}) - \boldsymbol{P}_{aj}\boldsymbol{P}_{aj}^{\top}}{n_{aj}^*}
\end{aligned}
$$

Unlike the case of no censoring, subjects who are censored will have non-zero covariance with patients who are not censored, as their estimated weighted survival is a function of $\hat{p}_{ajk}$. As such, patients who are censored before and after time $t_j$ will have different variance calculations. For a given subject $i$ in group $a$ who is not censored prior to $t_j$, we have:

$$
\begin{aligned}
Var\left(\log\left(\hat{S}_{ai}(t_j)\right)\right) &\approx \sum_{l=1}^{j} \frac{1}{(1 - \boldsymbol{W}^{\top}\boldsymbol{P}_{al})^2} Var\left(\sum_{k=1}^{K} w_k E_{ailk}\right) \\
&= \sum_{l=1}^{j} \frac{1}{(1 - \boldsymbol{W}^{\top}\boldsymbol{P}_{al})^2} \boldsymbol{W}^{\top}[diag(\boldsymbol{P}_{al}) - \boldsymbol{P}_{al}\boldsymbol{P}_{al}^{\top}]\boldsymbol{W}
\end{aligned}
$$

\noindent For a given subject $i$ in group $a$ who is censored just before $t_{l_i}, \ t_{l_i} < t_j$, we have:

$$
\begin{aligned}
Var\left(\log\left(\hat{S}_{ai}(t_j)\right)\right) 
&\approx \sum_{l=1}^{l_i-1} \frac{1}{(1 - \boldsymbol{W}^{\top}\boldsymbol{P}_{al})^2} \boldsymbol{W}^{\top}[diag(\boldsymbol{P}_{al}) - \boldsymbol{P}_{al}\boldsymbol{P}_{al}^{\top}]\boldsymbol{W} \\
&+ \sum_{l=l_i}^{j} \frac{1}{(1 - \boldsymbol{W}^{\top}\boldsymbol{P}_{al})^2} \boldsymbol{W}^{\top}[diag(\boldsymbol{P}_{al}) - \boldsymbol{P}_{al}\boldsymbol{P}_{al}^{\top}]\boldsymbol{W}/n_{al}^*
\end{aligned}
$$

\noindent where $n_{al}^*$ is the number alive and not censored prior to $t_l$ in group $a$. Therefore, for treatment group $a$, we have

$$
\begin{aligned}
Var\left(\hat{S}_a(t)\right) &= \frac{1}{n_a^2} \left[ \sum_{i=1}^{c_{aj}} Var\left(\hat{S}_{ai}(t)\right) + 2Cov\left(\sum_{i=1}^{c_{aj}} \hat{S}_{ai}(t), \sum_{i'=i+1}^{c_{aj}} \hat{S}_{ai'}(t)\right) \right. \\
&\qquad\quad \left. + \sum_{i=c_{aj}+1}^{n_a} Var\left(\hat{S}_{ai}(t)\right) + 2Cov\left(\sum_{i=1}^{c_{aj}} \hat{S}_{ai}(t), \sum_{i'=c_{aj}+1}^{n_a} \hat{S}_{ai'}(t)\right) \right] \\
&= \frac{1}{n_a^2} \left[ \sum_{i=1}^{c_{aj}} Var\left(\hat{S}_{ai}(t)\right) + \sum_{i=c_{aj}+1}^{n_a} Var\left(\hat{S}_{ai}(t)\right) + 2Cov\left(\sum_{i=1}^{c_{aj}} \hat{S}_{ai}(t), \sum_{i'=i+1}^{n_a} \hat{S}_{ai'}(t)\right) \right] \\
&\approx \frac{1}{n_a^2} \left[ \sum_{i=c_{aj}+1}^{n_a} \hat{S}_{ai}(t)^2 \left( \sum_{j: t_j \le t} \frac{1}{(1 - \boldsymbol{W}^{\top}\boldsymbol{P}_{aj})^2} \boldsymbol{W}^{\top}[diag(\boldsymbol{P}_{aj}) - \boldsymbol{P}_{aj}\boldsymbol{P}_{aj}^{\top}]\boldsymbol{W} \right) + extra \ term \right]
\end{aligned}
$$

See Appendix for full proof. Of note, the variance estimator for the weighted survival curve reduces to the variance estimator of (Nabipoor et al., 2023)\cite{RN12} when the number of censored patients, $c_aj$, is equal to zero but introduces additional terms when censoring occurs. The additional terms account for the contribution of censored subjects and their covariance with both censored and uncensored subjects. However, these additional terms do not resolve the underestimation associated with the original variance formulation. In the simplified setting with a single event type with weight one, the proposed point estimator reduces to the Kaplan–Meier estimator, but the corresponding variance estimator does not reduce to Greenwood's variance. This limitation is inherited from the original WCE variance formulation and is not specific to the proposed censoring adjustment. We investigate the resulting implications for confidence interval coverage and Type I error in our simulation studies in Section 3.

\section{Simulation Studies}
Through a series of simulation studies, we evaluated the proposed estimator's ability to estimate the theoretical event-weighted survival function under non-informative censoring, separately from the performance of the associated variance estimator. Point estimation was assessed using empirical bias and RMSE, while variance estimation was evaluated using confidence interval coverage and empirical Type I error. Event times were generated using a discrete-time multinomial distribution as described in Section 2.2. We consider three types of events, death, shock, and congestive heart failure (CHF), where shock and CHF can have recurrent events. Thus, at each time point, there are four potential states: death, shock, CHF, or no event. The following weights are used as in Armstrong et al., 2011\cite{RN4}: death = 1.0, shock = 0.5, and CHF = 0.3. 

We generated 5,000 datasets without censoring for each of our sets of parameters with fixed sample sizes $N$ and fixed pre-specified maximum follow-up time $T$. For all data generations, we assume that time to different types of events and recurrent events are independent. For each patient i in treatment group a, daily events $Y_{ai} (t)$ were simulated for $t=0,1,\dots,T$. Conditional on the fact that patient $i$ has not died by time $t$, $Y_{ai} (t)$ follows a multinomial distribution with four possible states: death, shock, CHF, or no event. Death was a terminal event that ends any future observation of events, while shock and CHF were allowed to recur on subsequent days. Event probabilities were derived from pre-specified event rates with values chosen to allow for a sufficient number of events to occur during follow-up such that the number of total events occurring within a treatment group would be impacted by the imposed censoring distribution. 

In the first set of simulation scenarios (Table 1), we assume that time to each type of event is exponentially distributed with pre-specified rate parameter $\lambda_{ak}$, where $a$ denotes the treatment group assignment and $k$ denotes the type of event. Following Equation (4), we calculate that the probability of a patient in group $a$ experiencing event $k$ at time $t$ is:

$$
p_{ak}(t) = \frac{\exp(-\lambda_{ak}(t^-)) - \exp(-\lambda_{ak}t)}{\exp(-\lambda_{a1}(t^-))}, k = 1, \dots, K
$$

In the second set of simulation scenarios (Table 2), we use non-exponential distribution such as gamma, log-normal, and Weibull distributions time to each type of event. We also assume that events occur independently of each other and that each patient can experience a maximum of one clinical event per day. 

For each day $t=0,1,\dots,T$, one of the four states is randomly drawn from a multinomial distribution based on the probabilities above. If a patient dies on day $t$, then they do not have events generated for days $t+1,…,T$. However, if death does not occur before day $T$, then the patient has events simulated for all $T$ days.

After generating these datasets without censoring, we next generated censoring times for each patient $i$ within each simulated dataset, where censoring rate ranged between 10\% and 90\% depending on simulation scenario. The censoring time for patient $i$ in treatment group $a$ is generated with a uniform distribution, $C_{ai}\sim Unif\left(0,\frac{T}{F_C (T)}\right)$, where $F_C (T)$ is the pre-specified censoring rate. For the censored dataset, for patient $i$ with censoring time $C_{ai}$, we remove any simulated clinical events that occur after $C_{ai}$. If patient $i$ has a simulated death time prior to $C_{ai}$, then the censoring time is ignored. Censoring is assumed to occur independently of event times and censoring times within treatment group $a$ are independent of each other. We perform the WCE analysis on the censored datasets with our proposed approach while WCE analysis results on the uncensored datasets are used for reference only.

For each simulated dataset, the group event-weighted survival estimates and their corresponding 95\% confidence bands are calculated based on the proposed methods at each time points. 

\subsection{Simulation Scenarios}
For our various simulation scenarios, we vary sample size per group ($n_a$), representing the same number of patients in each group under 1:1 randomization ratio, overall censoring event rate, $F_C (T)$,  at time $T$, representing the proportion of patients censored before the end of study, follow-up time ($T$), marginal hazard ratio (HR) for time to each type of event, and distribution used in for each time-to-event variables. Table 1 represents the simulation scenarios with exponential distributions for time to each type of events. 

\begin{table}[ht]
\centering
\resizebox{\textwidth}{!}{%
\arrayrulecolor{gridgray}
\begin{tabular}{|>{\centering\arraybackslash}m{2.5cm}|>{\centering\arraybackslash}m{1.3cm}|>{\centering\arraybackslash}m{1.1cm}|>{\centering\arraybackslash}m{2.1cm}|>{\centering\arraybackslash}m{3.4cm}|>{\centering\arraybackslash}m{3.4cm}|>{\centering\arraybackslash}m{3.2cm}|}
\hline
\multicolumn{7}{|c|}{\textbf{Table 1. Simulation Scenarios with Exponential Distributions}} \\
\hline
\rowcolor{headergray}
 & $\boldsymbol{n_a}$ & $\boldsymbol{T}$ & \textbf{Censoring Rate} $\boldsymbol{F_C(T)}$ & \textbf{Exponential Distribution Parameters: Treatment Group} & \textbf{Exponential Distribution Parameters: Control Group} & \textbf{Hazard Ratio} \\
\hline
\textbf{Scenario 1: Various Sample Size} & 100 \newline 250 \newline 500 \newline 1000 \newline 150 \newline 2000 & 90 & 0.5 & $\lambda_{death} = 0.005$ \newline $\lambda_{shock} = 0.0045$ \newline $\lambda_{CHF} = 0.003$ & $\lambda_{death} = 0.006$ \newline $\lambda_{shock} = 0.006$ \newline $\lambda_{CHF} = 0.004$ & $HR_{death} = 0.833$ \newline $HR_{shock} = 0.75$ \newline $HR_{CHF} = 0.75$ \\
\hline
\rowcolor{rowgray}
\textbf{Scenario 2: Various Follow-Up Time} & 500 & 30 \newline 60 \newline 90 \newline 120 \newline 150 \newline 180 & 0.5 & $\lambda_{death} = 0.005$ \newline $\lambda_{shock} = 0.0045$ \newline $\lambda_{CHF} = 0.003$ & $\lambda_{death} = 0.006$ \newline $\lambda_{shock} = 0.006$ \newline $\lambda_{CHF} = 0.004$ & $HR_{death} = 0.833$ \newline $HR_{shock} = 0.75$ \newline $HR_{CHF} = 0.75$ \\
\hline
\textbf{Scenario 3: Various Censoring Rate} & 1000 & 90 & 0 to 0.9 by 0.1 & $\lambda_{death} = 0.005$ \newline $\lambda_{shock} = 0.0045$ \newline $\lambda_{CHF} = 0.003$ & $\lambda_{death} = 0.006$ \newline $\lambda_{shock} = 0.006$ \newline $\lambda_{CHF} = 0.004$ & $HR_{death} = 0.833$ \newline $HR_{shock} = 0.75$ \newline $HR_{CHF} = 0.75$ \\
\hline
\rowcolor{rowgray}
\textbf{Scenario 4: Various Hazard Ratios} & 1000 & 90 & 0.5 & $\lambda_{death} = 0.005$ \newline $\lambda_{shock} = 0.0045$ \newline $\lambda_{CHF} = 0.003$ & $\lambda_{death} = 0.006$ \newline $\lambda_{shock} = 0.006$ \newline $\lambda_{CHF} = 0.004$ & \begin{tabular}{@{}l@{}} $HR_{death} = 0.7, 1, 1.3$ \\ $HR_{shock}= 0.7, 1, 1.3$ \\ $HR_{CHF}= 0.7, 1, 1.3$ \end{tabular} \\
\hline
\end{tabular}%
}
\end{table}

Table 2 describes the next set of simulation scenarios, where we used a mixture of exponential, gamma, lognormal, and Weibull distributions for time-to-each type of events. Event parameters for non-exponential distributions were selected to have a similar expected event time when compared to the exponentially distributed time-to-event outcomes. 
\newpage

\begin{table}[ht]
\centering
\resizebox{\textwidth}{!}{%
\arrayrulecolor{gridgray}
\begin{tabular}{|>{\centering\arraybackslash}m{2.5cm}|>{\centering\arraybackslash}m{1.3cm}|>{\centering\arraybackslash}m{1.1cm}|>{\centering\arraybackslash}m{1.9cm}|>{\centering\arraybackslash}m{3.3cm}|>{\centering\arraybackslash}m{4.5cm}|>{\centering\arraybackslash}m{4.5cm}|}
\hline
\multicolumn{7}{|c|}{\textbf{Table 2. Simulation Scenarios with non-Exponential Distributions}} \\
\hline
\rowcolor{headergray}
 & $\boldsymbol{n_a}$ & $\boldsymbol{T}$ & \textbf{Cens\-oring Rate} $\boldsymbol{F_C(T)}$ & \textbf{TTE Distributions} & \textbf{Distribution Parameters: Treatment Group} & \textbf{Distribution Parameters: Control Group} \\
\hline
\textbf{Scenario 5: Various Sample Size (Gamma)} & 100 \newline 250 \newline 500 \newline 1000 \newline 1500 \newline 2000 & 90 & 0.5 & Death: Gamma \newline Shock: Gamma \newline CHF: Gamma & $\alpha_{death} = 2, \beta_{\text{death}} = 0.01$ \newline $\alpha_{shock} = 2.5, \beta_{\text{shock}} = 0.011$ \newline $\alpha_{CHF} = 1.8, \beta_{\text{CHF}} = 0.006$ & $\alpha_{death} = 2.2, \beta_{\text{death}} = 0.012$ \newline $\alpha_{shock} = 2.4, \beta_{\text{shock}} = 0.013$ \newline $\alpha_{CHF} = 2, \beta_{\text{CHF}} = 0.008$ \\
\hline
\rowcolor{rowgray}
\textbf{Scenario 6: Various Censoring Rate (Gamma)} & 1000 & 90 & 0 to 0.9 by 0.1 & Death: Gamma \newline Shock: Gamma \newline CHF: Gamma & $\alpha_{death} = 2, \beta_{death} = 0.01$ \newline $\alpha_{shock} = 2.5, \beta_{shock} = 0.011$ \newline $\alpha_{CHF} = 1.8, \beta_{CHF} = 0.006$ & $\alpha_{death} = 2.2, \beta_{death} = 0.012$ \newline $\alpha_{shock} = 2.4, \beta_{shock} = 0.013$ \newline $\alpha_{CHF} = 2, \beta_{CHF} = 0.008$ \\
\hline
\textbf{Scenario 7: Various Sample Size (Lognormal)} & 100 \newline 250 \newline 500 \newline 1000 \newline 1500 \newline 2000 & 90 & 0.5 & Death: Lognormal \newline Shock: Lognormal \newline CHF: Lognormal & $\mu_{death} = 5.1, \sigma_{death} = 0.8$ \newline $\mu_{shock} = 5.3, \sigma_{shock} = 0.9$ \newline $\mu_{CHF} = 5.6, \sigma_{CHF} = 0.7$ & $\mu_{death} = 4.9, \sigma_{death} = 0.85$ \newline $\mu_{shock} = 5.1, \sigma_{shock} = 0.95$ \newline $\mu_{CHF} = 5.4, \sigma_{CHF} = 0.75$ \\
\hline
\rowcolor{rowgray}
\textbf{Scenario 8: Various Censoring Rate (Lognormal)} & 1000 & 90 & 0 to 0.9 by 0.1 & Death: Lognormal \newline Shock: Lognormal \newline CHF: Lognormal & $\mu_{death} = 5.1, \sigma_{death} = 0.8$ \newline $\mu_{shock} = 5.3, \sigma_{shock} = 0.9$ \newline $\mu_{CHF} = 5.6, \sigma_{CHF} = 0.7$ & $\mu_{death} = 4.9, \sigma_{death} = 0.85$ \newline $\mu_{shock} = 5.1, \sigma_{shock} = 0.95$ \newline $\mu_{CHF} = 5.4, \sigma_{CHF} = 0.75$ \\
\hline
\textbf{Scenario 9: Various Sample Size (Weibull)} & 100 \newline 250 \newline 500 \newline 1000 \newline 1500 \newline 2000 & 90 & 0.5 & Death: Weibull \newline Shock: Weibull \newline CHF: Weibull & $\lambda_{death} = 1.2, k_{death} = 210$ \newline $\lambda_{shock} = 1.1, k_{shock} = 240$ \newline $\lambda_{CHF} = 1.7, k_{CHF} = 300$ & $\lambda_{death} = 1.2, k_{death} = 180$ \newline $\lambda_{shock} = 1.2, k_{shock} = 200$ \newline $\lambda_{CHF} = 1.1, k_{CHF} = 260$ \\
\hline
\rowcolor{rowgray}
\textbf{Scenario 10: Various Censoring Rate (Weibull)} & 1000 & 90 & 0 to 0.9 by 0.1 & Death: Weibull \newline Shock: Weibull \newline CHF: Weibull & $\lambda_{death} = 1.2, k_{death} = 210$ \newline $\lambda_{shock} = 1.1, k_{shock} = 240$ \newline $\lambda_{CHF} = 1.7, k_{CHF} = 300$ & $\lambda_{death} = 1.2, k_{death} = 180$ \newline $\lambda_{shock} = 1.2, k_{shock} = 200$ \newline $\lambda_{CHF} = 1.1, k_{CHF} = 260$ \\
\hline
\textbf{Scenario 11: Various Sample Size (Mixed Distribution)} & 100 \newline 250 \newline 500 \newline 1000 \newline 1500 \newline 2000 & 90 & 0.5 & Death: Exponential \newline Shock: Gamma \newline CHF: Lognormal & $\lambda_{death} = 0.005,$ \newline $\alpha_{shock} = 2.5, \beta_{shock} = 0.011,$ \newline $\mu_{CHF} = 5.6, \sigma_{CHF} = 0.7$ & $\lambda_{death} = 0.006,$ \newline $\alpha_{shock} = 2.4, \beta_{shock} = 0.013,$ \newline $\mu_{CHF} = 5.4, \sigma_{CHF} = 0.75$ \\
\hline
\rowcolor{rowgray}
\textbf{Scenario 12: Various Censoring Rate (Mixed Distribution)} & 1000 & 90 & 0 to 0.9 by 0.1 & Death: Exponential \newline Shock: Gamma \newline CHF: Lognormal & $\lambda_{death} = 0.005,$ \newline $\alpha_{shock} = 2.5, \beta_{shock} = 0.011,$ \newline $\mu_{CHF} = 5.6, \sigma_{CHF} = 0.7$ & $\lambda_{death} = 0.006,$ \newline $\alpha_{shock} = 2.4, \beta_{shock} = 0.013,$ \newline $\mu_{CHF} = 5.4, \sigma_{CHF} = 0.75$ \\
\hline
\end{tabular}%
}
\end{table}

\subsection{Assessment of Performance}
We assess the performance of the proposed WCE estimate under censoring using several metrics evaluated at a pre-specified time point $t$. Absolute bias is defined as $|\hat{S}(t) - S(t)| \cdot 100$, where $\hat{S}(t)$ denotes the estimated weighted survival and $S(t)$ denotes the true weighted survival calculated from (3). We multiply the absolute bias by a factor of 100 to improve interpretability given the small magnitude of the estimates. Coverage probability (CP) is computed as the proportion of our 5,000 simulated datasets in which the true value $S(t)$ lies within the estimated 95\% confidence interval for $\hat{S}(t)$. To assess Monte Carlo variability, we consider the estimated coverage to significantly deviate from the nominal 95\% level if it falls outside the interval $0.95 \pm 1.96\sqrt{0.95(0.05)/5000} = (0.944, 0.956)$, which represents the sampling variability of the estimated CP under a binomial model with success probability of 0.95. Accuracy of our proposed estimate is further summarized using the root mean square error (RMSE), defined as $\sqrt{\frac{1}{5000}\sum_{m=1}^{5000}(\hat{S}^{(m)}(t) - S(t))^2}$ , where $\hat{S}^{(m)}(t)$ denotes the estimated event-weighted survival from the $m^{th}$ simulation and $S(t)$ denotes the true event-weighted survival.

Finally, we compute statistical power under both censored and uncensored settings. Power is defined as the proportion of simulations in which a statistically significant difference between treatment and control groups is detected at time $t$. To calculate power with and without censoring, we test the null hypothesis $H_0: S_1(t) = S_0(t)$ vs. $H_1: S_1(t) \neq S_0(t)$ at a fixed follow-up time point $t$, where $\hat{S}_1(t)$ and $\hat{S}_0(t)$ denote the estimated survival probabilities in the treatment and control groups, respectively. The test statistic is given by:

$$
Z = \frac{\hat{S}_0(t) - \hat{S}_1(t)}{\sqrt{Var\left(\hat{S}_0(t)\right) + Var(\hat{S}_1(t))}}
$$

Under $H_0$, $Z$ has an approximately standard normal distribution. Therefore, we reject $H_0$ if $|Z| > z_{1-\frac{\alpha}{2}}$ where $\alpha = 0.05$. Power is then estimated as the proportion of simulated datasets for which the null hypothesis is rejected. We compute power using both the simulated datasets with censoring and without censoring to quantify the impact of censoring on estimated power.

For all simulation scenarios, we calculate summary statistics and power at half of the total follow-up time, $t=T/2$. In most scenarios, this time point corresponds to 45 days (with $T=90$). However, for Scenario 2, the time point used to calculate summary statistics and power will vary with $T$. We present $t=T/2$ in our result tables below to balance early and late follow-up. To assess sensitivity to this choice of time point, results across all time points for simulation scenarios 1 and 3 are presented in Figures 4 and 5, which demonstrate similar estimation performance over time.

\subsection{Simulation Results}
We present a subset of simulation results from scenarios 1, 3, and 4 in Table 3 below. In these scenarios, time-to-event outcomes were generated under exponential distributions. A fixed follow-up period of 90 days was used, and, therefore, all summary measures were evaluated at the pre-specified time point $T=45$.

\begin{table}[ht]
\centering
\resizebox{\textwidth}{!}{%
\arrayrulecolor{gridgray}
\begin{tabular}{|>{\centering\arraybackslash}m{2.2cm}|>{\centering\arraybackslash}m{1.1cm}|>{\centering\arraybackslash}m{1.6cm}|>{\centering\arraybackslash}m{2.7cm}|>{\centering\arraybackslash}m{1.2cm}|>{\centering\arraybackslash}m{1.3cm}|>{\centering\arraybackslash}m{1.1cm}|>{\centering\arraybackslash}m{1.3cm}|>{\centering\arraybackslash}m{1.7cm}|>{\centering\arraybackslash}m{2.0cm}|>{\centering\arraybackslash}m{2.0cm}|>{\centering\arraybackslash}m{2.0cm}|}
\hline
\multicolumn{12}{|c|}{\textbf{Table 3. Simulation Results at Day 45 for Scenarios 1, 3, and 4}} \\
\hline
\rowcolor{headergray}
\textbf{Scenario} & $\boldsymbol{n_a}$ & \textbf{Censoring Rate} & \textbf{Hazard Ratios} & $\boldsymbol{S(45)}$ & \textbf{|Bias|* 100} & \textbf{CP} & \textbf{RMSE} & \textbf{Power with Censoring} & \textbf{Power with Censoring: Monte Carlo SE} & \textbf{Power without Censoring} & \textbf{Power without Censoring: Monte Carlo SE} \\
\hline
 & 100 & & & 0.716 & 0.013 & 0.914 & 0.0418 & 0.159 & 0.154 & 0.168 & 0.164 \\
\cline{2-2}\cline{5-12}
 & \cellcolor{rowgray}250 & & & \cellcolor{rowgray}0.716 & \cellcolor{rowgray}0.027 & \cellcolor{rowgray}0.924 & \cellcolor{rowgray}0.0258 & \cellcolor{rowgray}0.305 & \cellcolor{rowgray}0.316 & \cellcolor{rowgray}0.350 & \cellcolor{rowgray}0.354 \\
\cline{2-2}\cline{5-12}
 & 500 & & & 0.716 & 0.003 & 0.923 & 0.0184 & 0.543 & 0.546 & 0.602 & 0.605 \\
\cline{2-2}\cline{5-12}
 & \cellcolor{rowgray}1000 & & & \cellcolor{rowgray}0.716 & \cellcolor{rowgray}0.005 & \cellcolor{rowgray}0.916 & \cellcolor{rowgray}0.0130 & \cellcolor{rowgray}0.834 & \cellcolor{rowgray}0.839 & \cellcolor{rowgray}0.880 & \cellcolor{rowgray}0.880 \\
\cline{2-2}\cline{5-12}
 & 1500 & & & 0.716 & 0.014 & 0.915 & 0.0109 & 0.947 & 0.945 & 0.970 & 0.969 \\
\cline{2-2}\cline{5-12}
\multirow{-6}{2.2cm}{\centering\textbf{Scenario 1: Various Sample Size}} & \cellcolor{rowgray}2000 & \multirow{-6}{*}{0.5} & \multirow{-6}{2.7cm}{\centering $HR_{death} = 0.833$ \\ $HR_{CHF} = 0.75$ \\ $HR_{shock} = 0.75$} & \cellcolor{rowgray}0.716 & \cellcolor{rowgray}0.014 & \cellcolor{rowgray}0.912 & \cellcolor{rowgray}0.0094 & \cellcolor{rowgray}0.984 & \cellcolor{rowgray}0.985 & \cellcolor{rowgray}0.994 & \cellcolor{rowgray}0.994 \\
\hline
 & & 0.1 & & 0.716 & 0.000 & 0.930 & 0.0124 & 0.889 & 0.860 & 0.894 & 0.867 \\
\cline{3-3}\cline{5-12}
 & & \cellcolor{rowgray}0.2 & & \cellcolor{rowgray}0.716 & \cellcolor{rowgray}0.002 & \cellcolor{rowgray}0.926 & \cellcolor{rowgray}0.0125 & \cellcolor{rowgray}0.886 & \cellcolor{rowgray}0.850 & \cellcolor{rowgray}0.894 & \cellcolor{rowgray}0.867 \\
\cline{3-3}\cline{5-12}
 & & 0.3 & & 0.716 & 0.002 & 0.924 & 0.0126 & 0.880 & 0.843 & 0.894 & 0.867 \\
\cline{3-3}\cline{5-12}
 & & \cellcolor{rowgray}0.4 & & \cellcolor{rowgray}0.716 & \cellcolor{rowgray}0.006 & \cellcolor{rowgray}0.919 & \cellcolor{rowgray}0.0128 & \cellcolor{rowgray}0.877 & \cellcolor{rowgray}0.832 & \cellcolor{rowgray}0.894 & \cellcolor{rowgray}0.867 \\
\cline{3-3}\cline{5-12}
 & & 0.5 & & 0.716 & 0.005 & 0.916 & 0.0130 & 0.874 & 0.824 & 0.894 & 0.867 \\
\cline{3-3}\cline{5-12}
 & & \cellcolor{rowgray}0.6 & & \cellcolor{rowgray}0.716 & \cellcolor{rowgray}0.006 & \cellcolor{rowgray}0.915 & \cellcolor{rowgray}0.0132 & \cellcolor{rowgray}0.867 & \cellcolor{rowgray}0.816 & \cellcolor{rowgray}0.894 & \cellcolor{rowgray}0.867 \\
\cline{3-3}\cline{5-12}
 & & 0.7 & & 0.716 & 0.006 & 0.913 & 0.0135 & 0.860 & 0.804 & 0.894 & 0.867 \\
\cline{3-3}\cline{5-12}
 & & \cellcolor{rowgray}0.8 & & \cellcolor{rowgray}0.716 & \cellcolor{rowgray}0.006 & \cellcolor{rowgray}0.913 & \cellcolor{rowgray}0.0137 & \cellcolor{rowgray}0.852 & \cellcolor{rowgray}0.792 & \cellcolor{rowgray}0.894 & \cellcolor{rowgray}0.867 \\
\cline{3-3}\cline{5-12}
\multirow{-9}{2.2cm}{\centering\textbf{Scenario 3: Various Censoring Rate}} & \multirow{-9}{*}{1000} & 0.9 & \multirow{-9}{2.7cm}{\centering $HR_{death} = 0.833$ \\ $HR_{CHF} = 0.75$ \\ $HR_{shock} = 0.75$} & 0.716 & 0.007 & 0.910 & 0.0139 & 0.846 & 0.777 & 0.894 & 0.867 \\
\hline
 & & & \cellcolor{rowgray}\begin{tabular}{@{}l@{}} $HR_{death} = 0.8$ \\ $HR_{CHF} = 0.8$ \\ $HR_{Shock} = 0.8$ \end{tabular} & \cellcolor{rowgray}0.716 & \cellcolor{rowgray}0.010 & \cellcolor{rowgray}0.919 & \cellcolor{rowgray}0.0129 & \cellcolor{rowgray}0.878 & \cellcolor{rowgray}0.828 & \cellcolor{rowgray}0.898 & \cellcolor{rowgray}0.872 \\
\cline{4-12}
 & & & \begin{tabular}{@{}l@{}} $HR_{death} = 0.8$ \\ $HR_{CHF} = 1.25$ \\ $HR_{Shock} = 1.25$ \end{tabular} & 0.668 & 0.002 & 0.918 & 0.0128 & 0.102 & 0.063 & 0.089 & 0.067 \\
\cline{4-12}
 & & & \cellcolor{rowgray}\begin{tabular}{@{}l@{}} $HR_{death} = 1$ \\ $HR_{CHF} = 0.8$ \\ $HR_{Shock} = 0.8$ \end{tabular} & \cellcolor{rowgray}0.683 & \cellcolor{rowgray}0.005 & \cellcolor{rowgray}0.919 & \cellcolor{rowgray}0.0135 & \cellcolor{rowgray}0.275 & \cellcolor{rowgray}0.200 & \cellcolor{rowgray}0.277 & \cellcolor{rowgray}0.228 \\
\cline{4-12}
 & & & \begin{tabular}{@{}l@{}} $HR_{death} = 1$ \\ $HR_{CHF} = 0.8$ \\ $HR_{Shock} = 1.25$ \end{tabular} & 0.657 & 0.012 & 0.919 & 0.0133 & 0.092 & 0.057 & 0.077 & 0.053 \\
\cline{4-12}
 & & & \cellcolor{rowgray}\begin{tabular}{@{}l@{}} $\boldsymbol{HR_{death} = 1}$ \\ $\boldsymbol{HR_{CHF} = 1}$ \\ $\boldsymbol{HR_{Shock} = 1}$ \end{tabular} & \cellcolor{rowgray}0.662 & \cellcolor{rowgray}0.026 & \cellcolor{rowgray}0.919 & \cellcolor{rowgray}0.0135 & \cellcolor{rowgray}\textbf{0.079} & \cellcolor{rowgray}\textbf{0.050} & \cellcolor{rowgray}\textbf{0.070} & \cellcolor{rowgray}\textbf{0.051} \\
\cline{4-12}
 & & & \begin{tabular}{@{}l@{}} $HR_{death} = 1$ \\ $HR_{CHF} = 1.25$ \\ $HR_{Shock} = 0.8$ \end{tabular} & 0.662 & 0.016 & 0.913 & 0.0134 & 0.081 & 0.049 & 0.073 & 0.051 \\
\cline{4-12}
\multirow{-17}{2.2cm}{\centering\textbf{Scenario 4: Various Hazard Ratios}} & \multirow{-17}{*}{1000} & \multirow{-17}{*}{0.5} & \cellcolor{rowgray}\begin{tabular}{@{}l@{}} $HR_{death} = 1.25$ \\ $HR_{CHF} = 1.25$ \\ $HR_{Shock} = 1.25$ \end{tabular} & \cellcolor{rowgray}0.601 & \cellcolor{rowgray}0.023 & \cellcolor{rowgray}0.915 & \cellcolor{rowgray}0.0135 & \cellcolor{rowgray}0.923 & \cellcolor{rowgray}0.881 & \cellcolor{rowgray}0.938 & \cellcolor{rowgray}0.914 \\
\hline
\multicolumn{12}{|l|}{\parbox{20.5cm}{\vspace{3pt}\textbf{Bolded power indicates the simulated Type I error under the null hypothesis (i.e., when the hazard ratios for all three clinical events are equal to 1).}\vspace{3pt}}} \\
\hline
\end{tabular}%
}
\end{table}

The proposed event-weighted survival estimator demonstrated negligible bias across the simulation settings investigated. Absolute bias results for Scenarios 1 and 3 are shown in panels A and C of Figures 4 and 5, respectively. Across all settings, absolute bias was consistently small (< 0.0003 in the scenarios presented), indicating robust estimation under censoring and realistic clinical trial scenarios (e.g., small sample size, large patient drop-out, or long follow-up periods). Similar performance was observed across the additional scenarios using gamma, log-normal, Weibull, and mixed event-time distributions. These findings demonstrate that the proposed censoring adjustment successfully estimates the underlying theoretical event-weighted survival function under the non-informative censoring assumption across a broad range of simulated settings. Further, the RMSE remained small across all investigated settings, with an expected modest increase under smaller sample sizes, longer follow-up durations, and higher censoring.

\begin{figure}[h]
    \centering    \includegraphics[width=\textwidth]{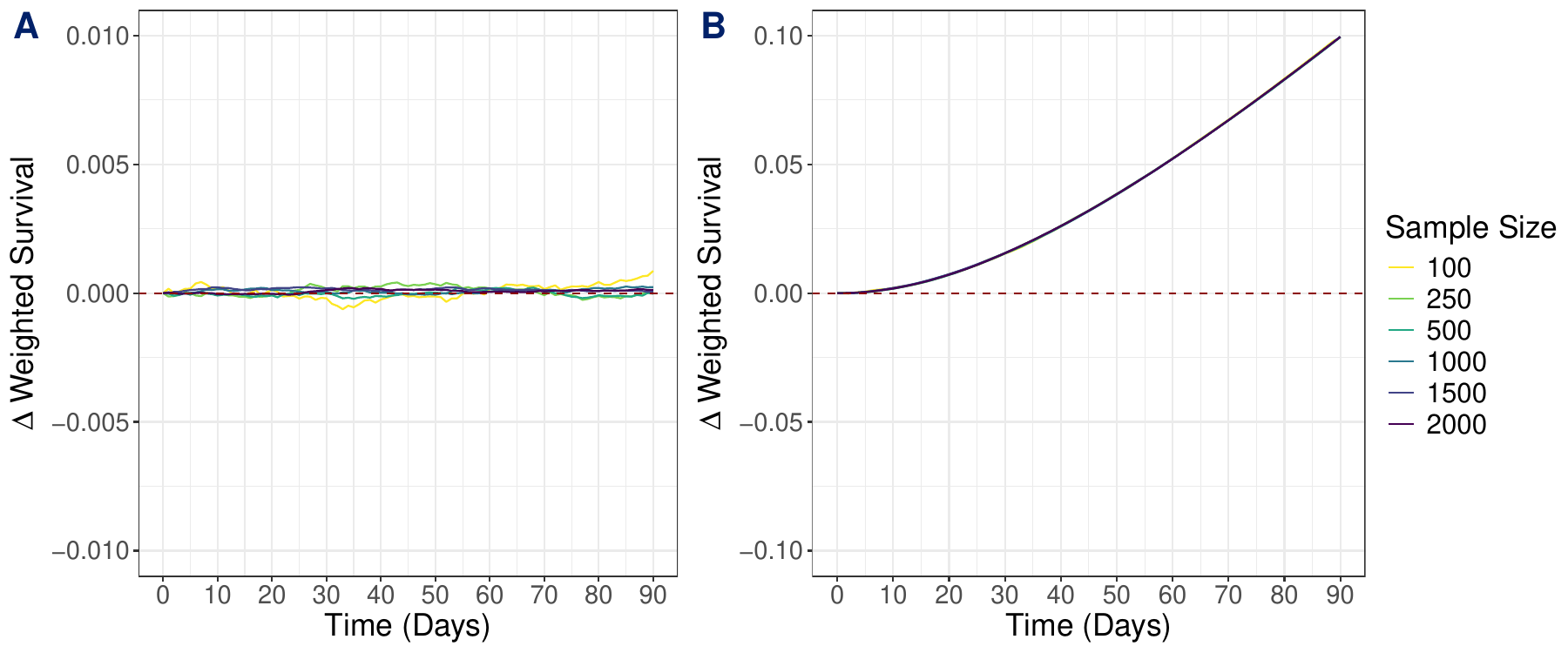}
    \captionsetup{ singlelinecheck=off} %
    \caption{Results from simulation Scenario 1, single arm. Panel A: difference in estimate between censored data and theoretical curve; Panel B: difference in estimate between ignoring censoring (i.e., last observation carried forward) and theoretical curve}
    \label{fig: Fig4}
\end{figure}

\begin{figure}[h]
    \centering    \includegraphics[width=\textwidth]{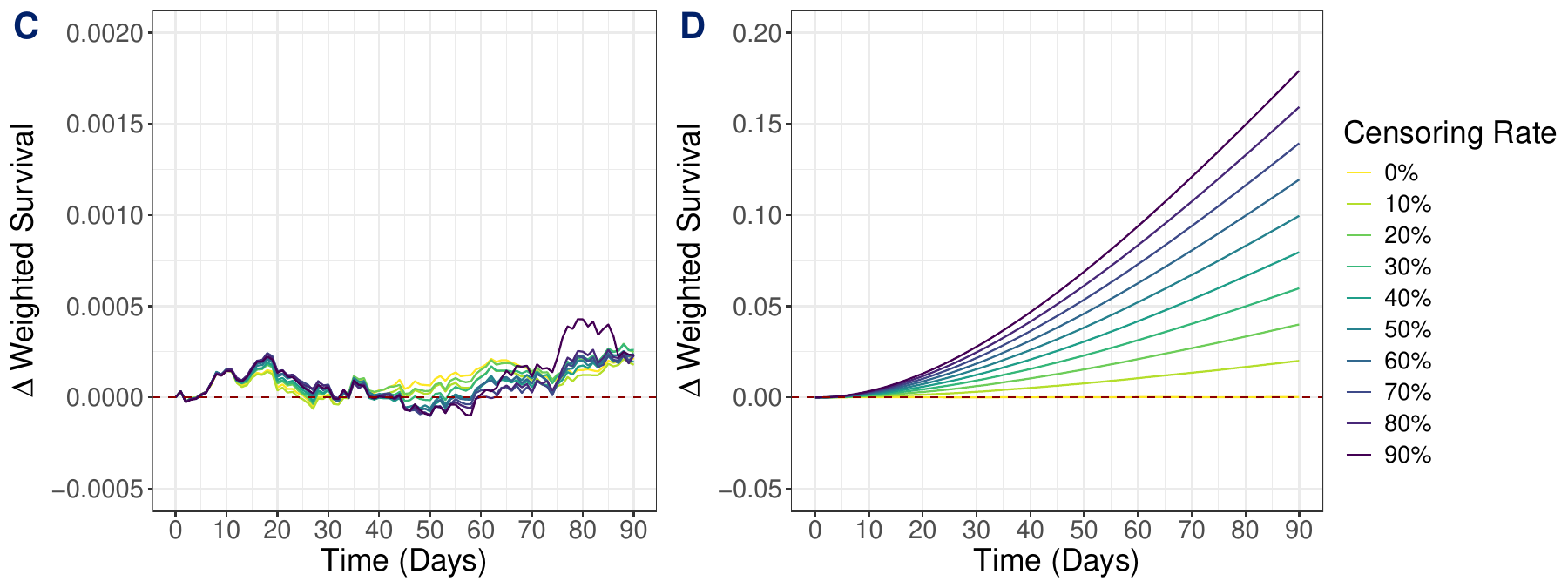}
    \captionsetup{ singlelinecheck=off} %
    \caption{Results from simulation Scenario 3, single arm. Panel C: difference in estimate between censored data and theoretical curve; Panel D: difference in estimate between ignoring censoring (i.e., last observation carried forward) and theoretical curve}
    \label{fig: Fig5}
\end{figure}

In contrast, the existing approach that ignores censoring by carrying forward each subject's last observed event-weighted survival consistently overestimated event-weighted survival. Panels B and D of Figures 4 and 5 display the difference in the last observation carried forward event-weighted survival estimate and the true event-weighted survival. This resulted in an underestimate of the cumulative weighted burden of clinical events, with the discrepancy increasing over follow-up. These findings highlight the importance of appropriately accounting for incomplete follow-up when estimating event-weighted survival.

Although the proposed point estimator demonstrated negligible bias across the simulation settings, the associated variance estimator did not provide adequate confidence interval coverage. Empirical coverage probabilities ranged from 0.902 to 0.932, consistently below the nominal 95\% level and outside the prespecified Monte Carlo interval of (0.944, 0.956). Importantly, this undercoverage was observed both with and without censoring and did not diminish with increasing sample size (0.914 for $n_a = 100$ vs. 0.912 for $n_a = 2000$), suggesting that it reflects limitations of the variance formulation rather than bias in the proposed point estimator or an artifact introduced by the censoring adjustment.

The proposed variance estimator extends that of Nabipoor et al. (2023)\cite{RN12} and reduces to the original formulation in the absence of censoring. Thus, the observed underestimation of variance is inherited from the existing WCE variance framework. Although CP decreased further with increasing follow-up duration (0.932 at $T = 30$ to 0.902 at $T =180$) and censoring rates (0.930 with 10\% censoring to 0.910 with 90\% censoring), the persistence of undercoverage in the absence of censoring demonstrates that the issue is not unique to our proposed extension. Further development of the variance estimator is necessary to obtain reliable confidence intervals for event-weighted survival.

The bolded row in Table 3 corresponds to the null scenario, where the hazard ratios for all outcomes are equal to 1, indicating no treatment effect. The empirical Type I error was 0.079 with censoring and 0.070 without censoring, both exceeding the nominal 0.05, suggesting that the pointwise test is anti-conservative. To investigate the source of the inflated Type I error, we repeated the hypothesis tests using the Monte Carlo standard error of the estimated treatment difference in place of the proposed variance estimator. When Monte Carlo standard errors were used, the empirical Type I error was 0.050 with censoring and 0.051 without censoring. This comparison indicates that the inflated Type I error is attributable to underestimation of the variance rather than bias in the proposed point estimator. Moreover, elevated Type I error in the absence of censoring demonstrates that this limitation is present in the original variance formulation and is carried forward in the proposed extension. Refining the variance estimator is a priority for future work. We note that Type I error here is evaluated pointwise, at a single pre-specified time, which may be of limited use in practice, where a comparison of the full weighted survival curves is typically of interest. Developing a global test analogous to the log-rank test is also a part of our future work.

Power increases with increasing sample size in Scenario 1 and follow-up time in Scenario 2 while decreasing with higher censoring in Scenario 3. Across these scenarios, power with censoring was generally, although not uniformly, lower than power without censoring. This pattern held both when the test used the proposed estimated variances and when it used the Monte Carlo standard errors, although power based on the estimated variances was generally higher. The observed power based on the proposed variance estimator may be overstated due to variance underestimation. This pattern was less consistent in Scenario 4, where treatment effects varied across clinical outcomes. More specifically, scenarios with a treatment effect for death were more likely to demonstrate higher power without censoring than with censoring.

Of note, for Scenario 4, all permutations of hazard ratios 0.8, 1, and 1.25 across the three clinical outcomes were considered. To avoid redundancy, a subset of results is presented to highlight distinct treatment effect patterns, including scenarios in which treatment effects are consistent across all outcomes, differ in direction across outcomes, or are limited to lower-weighted outcomes in the absence of an effect on the highest-weighted outcome. These scenarios were selected to demonstrate the performance of the proposed methods under a range of clinically and statistically relevant treatment effect profiles, including the global null scenario in which there is no treatment effect on any outcome. Full results across all permutations are provided in the supplemental simulation results.

\begin{table}[ht]
\centering
\resizebox{\textwidth}{!}{%
\arrayrulecolor{gridgray}
\begin{tabular}{|>{\centering\arraybackslash}m{2.1cm}|>{\centering\arraybackslash}m{1.7cm}|>{\centering\arraybackslash}m{1.8cm}|>{\centering\arraybackslash}m{1.6cm}|>{\centering\arraybackslash}m{1.3cm}|>{\centering\arraybackslash}m{1.3cm}|>{\centering\arraybackslash}m{1.1cm}|>{\centering\arraybackslash}m{1.3cm}|>{\centering\arraybackslash}m{1.8cm}|>{\centering\arraybackslash}m{2.1cm}|>{\centering\arraybackslash}m{1.8cm}|>{\centering\arraybackslash}m{2.1cm}|}
\hline
\multicolumn{12}{|c|}{\textbf{Table 4. Simulation Results at $\boldsymbol{T/2}$ for Scenario 2}} \\
\hline
\rowcolor{headergray}
\textbf{Scenario} & \textbf{Sample Size per Arm} & \textbf{Censoring Rate} & \textbf{Follow-Up Time (Days)} & $\boldsymbol{S\left(\frac{T}{2}\right)}$ & \textbf{|Bias|* 100} & \textbf{CP} & \textbf{RMSE} & \textbf{Power with Censoring} & \textbf{Power with Censoring: Monte Carlo SE} & \textbf{Power without Censoring} & \textbf{Power without Censoring: Monte Carlo SE} \\
\hline
 & & & 30 & 0.891 & 0.015 & 0.932 & 0.0092 & 0.506 & 0.459 & 0.519 & 0.512 \\
\cline{4-12}
 & & & \cellcolor{rowgray}60 & \cellcolor{rowgray}0.797 & \cellcolor{rowgray}0.025 & \cellcolor{rowgray}0.918 & \cellcolor{rowgray}0.0119 & \cellcolor{rowgray}0.756 & \cellcolor{rowgray}0.685 & \cellcolor{rowgray}0.780 & \cellcolor{rowgray}0.745 \\
\cline{4-12}
 & & & 90 & 0.716 & 0.022 & 0.917 & 0.0131 & 0.869 & 0.818 & 0.892 & 0.868 \\
\cline{4-12}
 & & & \cellcolor{rowgray}120 & \cellcolor{rowgray}0.645 & \cellcolor{rowgray}0.019 & \cellcolor{rowgray}0.918 & \cellcolor{rowgray}0.0134 & \cellcolor{rowgray}0.935 & \cellcolor{rowgray}0.904 & \cellcolor{rowgray}0.952 & \cellcolor{rowgray}0.937 \\
\cline{4-12}
 & & & 150 & 0.584 & 0.014 & 0.915 & 0.0138 & 0.959 & 0.933 & 0.974 & 0.960 \\
\cline{4-12}
\multirow{-6}{2.1cm}{\centering\textbf{Scenario 2: Various Follow-Up Duration}} & \multirow{-6}{*}{1000} & \multirow{-6}{*}{0.5} & \cellcolor{rowgray}180 & \cellcolor{rowgray}0.529 & \cellcolor{rowgray}0.002 & \cellcolor{rowgray}0.902 & \cellcolor{rowgray}0.0141 & \cellcolor{rowgray}0.976 & \cellcolor{rowgray}0.947 & \cellcolor{rowgray}0.985 & \cellcolor{rowgray}0.972 \\
\hline
\end{tabular}%
}
\end{table}

The above findings are consistent with the results from the supplemental simulations (Scenarios 5 – 12), where different distributions were used to simulate event times for the clinical outcomes. Across all additional settings, the proposed weighted survival estimator remains minimally unbiased with low RMSE. In all additional scenarios, power increased monotonically with sample size and decreased monotonically with increasing censoring rate. 

\section{Real Data Application}
We apply our proposed method to data from the TRILOGY-ACS clinical trial for illustration. TRILOGY-ACS was a double-blind, double-dummy, active control, Phase 3 clinical trial investigating the effect of intensified platelet inhibition for patients with unstable angina or MI without ST-segment evaluation (Roe, et al., 2012\cite{RN16}). The TRILOGY-ACS trial randomized 9,326 patients with MI without ST-segment elevation to prasugrel or clopidogrel using a 1:1 randomization ratio. Patients subsequently received daily blinded maintenance therapy with prasugrel (5 or 10 mg based on age and body weight) or clopidogrel (75 mg), as determined by initial treatment assignment. The primary endpoint was the composite of cardiovascular death, nonfatal MI, or nonfatal stroke among patients under the age of 75 years old. The longest follow-up was approximately 40 months, although the initial analysis of the trial data used observations through Month 30.

The purpose of this application is to illustrate the use of the proposed WCE estimator in a clinical trial with substantial incomplete follow-up and to demonstrate the practical implications of accounting for censoring when estimating cumulative weighted event burden. We apply our proposed WCE method as outlined in section 2 to the trial data to estimate event-weighted survival at each time point during follow-up. The TRILOGY-ACS trial’s primary endpoint was a composite of death from cardiovascular causes, nonfatal MI or nonfatal stroke. For our illustration, we use three types of events, death due to any cause, stroke, and MI where both stroke and MI can re-recurring in the WCE analysis, with event summary statistics provided in Table 5. Weights for the event types used in both analyses are from Delphi Panel-based weights derived from clinical experts for the indicated events in specific clinical populations (Armstrong et al., 2011\cite{RN4}; Bakal, Westerhout, et al., 2015\cite{RN7}; Bakal et al., 2013\cite{RN6}). 

\begin{table}[ht]
\centering
\resizebox{\textwidth}{!}{%
\begin{tabular}{|>{\centering\arraybackslash}m{2.2cm}|c|>{\centering\arraybackslash}m{2.3cm}|c|c|>{\centering\arraybackslash}m{4.2cm}|>{\centering\arraybackslash}m{2.2cm}|}
\hline
\multicolumn{7}{|c|}{\textbf{Table 5: Event Summary Statistics from TRILOGY-ACS}} \\
\hline
\textbf{Trial} & \textbf{N} & \textbf{\# (\%) Patients Censored} & \textbf{Event Type} & \textbf{\# Events by Type} & \textbf{Mean (Range) \# Events per Patient among Those with Events} & \textbf{Delphi Panel Weights} \\
\hline
\multirow{3}{2.2cm}{\centering\textbf{TRILOGY-ACS}} & \multirow{3}{*}{9,326} & \multirow{3}{2.3cm}{\centering 7,429 (79.7\%)} & Death & 786 & 1 (1, 1) & 1.0 \\
\cline{4-7}
 & & & Stroke & 131 & 1.04 (1, 3) & 0.47 \\
\cline{4-7}
 & & & Re-MI & 955 & 1.328 (1, 7) & 0.38 \\
\hline
\end{tabular}%
}
\end{table}

For hypothesis testing between the two groups, we computed weighted events per 100 patients, similarly to calculation done in the ASSENT-3 trial (Armstrong et al., 2011\cite{RN4}). The weighted events per 100 patients, which can also be considered as the number of death-equivalent events at time $t$, is estimated to be $100*(1-\hat{S}_a (t))$ for group $a$. These represent the cumulative weighted burden of clinical outcomes at a particular time point, where each component of the composite is scaled in severity relative to death. This representation equates the cumulative weighted burden to the expected number of death-equivalent events per 100 patients, improving the interpretability of and intuition behind the estimated treatment effect for a clinical audience. To assess the treatment effect, we test the null hypothesis $H_0:100*(1-S_1 (t))=100*(1-S_0 (t))$ with $t=450$ days (i.e., 15 months). A Z-test based on the estimated standard error of the difference is used for the hypothesis testing. We also provide the points estimates and 95\% confidence intervales for the death-equivalent events at these time points.

The estimated event-weighted survival curves for the two treatment groups are displayed in Figure 6 panel A. Differences in the cumulative number of death-equivalent events between the two groups appear minimal over most of the follow-up period, although separation between the curves increases as follow-up approaches 30 months. We quantify this effect by computing the number of death-equivalent events per 100 patients in each treatment group halfway through the total follow-up period (Month 15). We do not report estimates at Month 30 since a substantial number of patients are censored before the end of follow-up. Given the high censoring observed in TRILOGY-ACS, the variance of the weighted survival estimator increases towards the end of follow-up, reducing precision of our estimates. As such, earlier time points provide more robust and interpretable estimates of the cumulative weighted damage experienced by patients within each treatment group.

At Month 15, there were an estimated 9.99 death-equivalent events per 100 patients in the prasugrel group (95\% CI: 9.20 – 10.77) and 10.40 death-equivalent events per 100 patients in the clopidogrel group (95\% CI: 9.59 – 11.21). This corresponds to 0.41 fewer death-equivalent events per 100 patients in the prasugrel group at Month 15 as compared to the clopidogrel group (95\% CI: -1.54 – 0.71, p = 0.47).  This result is consistent with the previous conclusions while quantifying the death-equivalent numbers based on event weighting. 

\begin{figure}[h]
    \centering    \includegraphics[width=\textwidth]{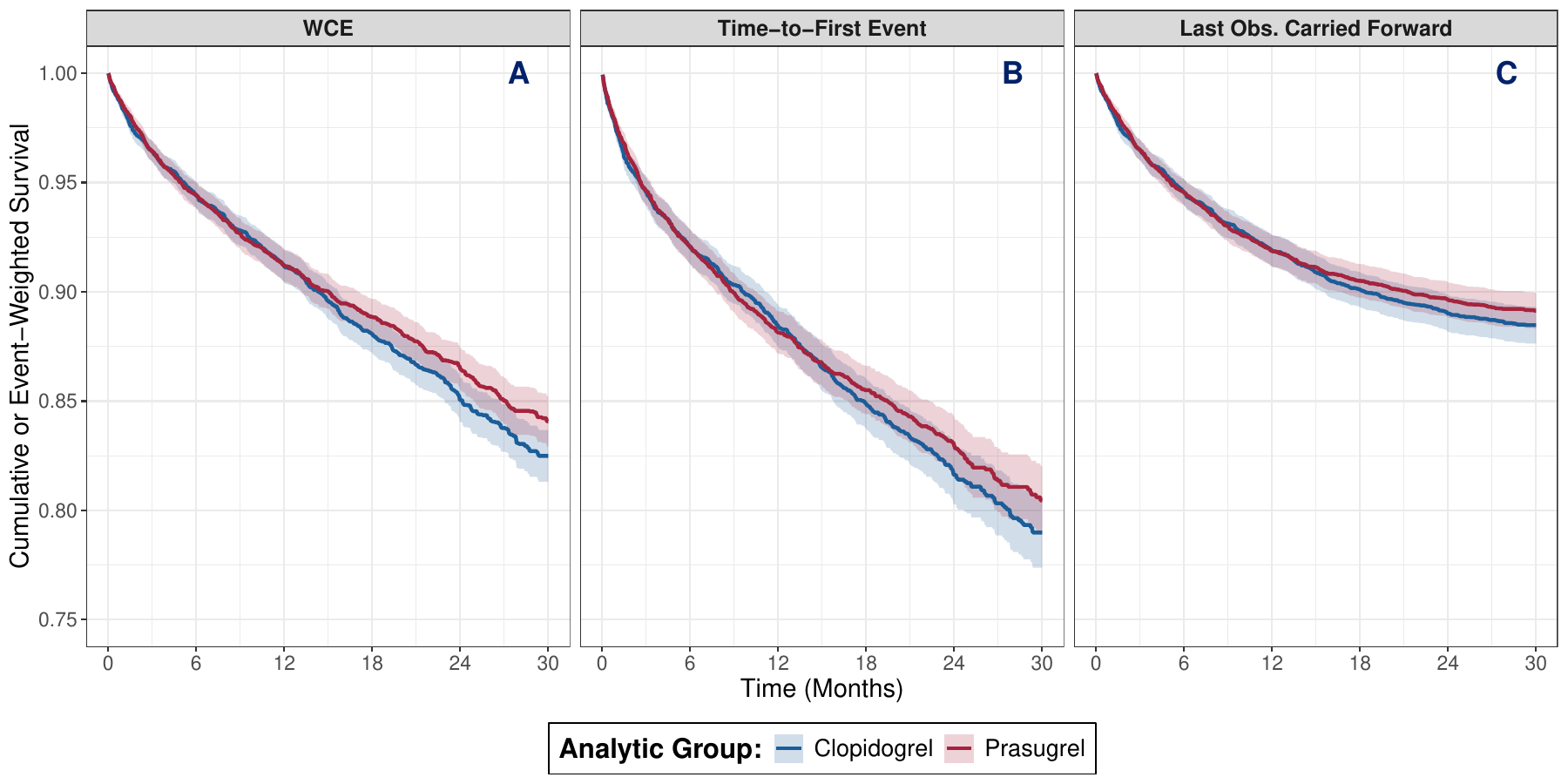}
    \captionsetup{ singlelinecheck=off} %
    \caption{WCE results from TRILOGY-ACS trial data (Panel A) compared to time-to-first-event analysis (Panel B) and analysis ignoring censoring (i.e., last observation carried forward).}
    \label{fig: Fig6}
\end{figure}

The original analysis of TRILOGY-ACS using the traditional time-to-first event composite endpoint (Figure 6, Panel B), did not identify a statistically significant difference between prasugrel and clopidogrel at Month 30 (HR: 0.96, 95\% CI: 0.86 – 1.06). Bakal, Roe, et al. (2015)\cite{RN5} applied both win ratio and WCE approaches without accounting for censoring in TRILOGY-ACS trial data. Neither the win ratio nor WCE analyses detected a significant difference between the two treatment groups at 30 months (WR: 1.05, 95\% CI: 0.94 – 1.18).

Finally, we examined the impact of ignoring censoring by comparing the proposed estimator with the existing approach that carries forward each subject's last observed event-weighted survival following censoring (Figure 6, Panel C). Consistent with our simulation findings, ignoring censoring resulted in higher estimated event-weighted survival in both treatment groups, corresponding to an underestimate of the cumulative weighted burden of clinical events. The estimated number of death-equivalent events per 100 patients were 8.88 (95\% CI: 8.13–9.62) and 9.09 (95\% CI: 8.33–9.85) for prasugrel and clopidogrel, respectively, at Month 15. These estimates are lower than those obtained using the proposed censoring-adjusted approach, illustrating the potential for substantial bias that compounds over time when incomplete follow-up is not appropriately addressed.

\section{Discussion}
In this work, we established a theoretical event-weighted survival function as the basis for the existing WCE framework and extended its estimation to accommodate non-informative censoring. The proposed estimator builds upon the individual-level weighted survival formulation of Nabipoor et al. (2023)\cite{RN12}, extending its applicability to clinical trial settings where incomplete follow-up is present. Through extensive simulation studies, we demonstrated that the proposed estimator has negligible bias under non-informative censoring across a range of sample sizes, censoring rates, follow-up durations, and event-time distributions. In contrast, the existing approach that ignores censoring by carrying forward each subject's last observed event-weighted survival systematically overestimates event-weighted survival and underestimates cumulative weighted event burden. These findings demonstrate the importance of appropriately accounting for incomplete follow-up when estimating event-weighted survival.

We extended the delta-method variance of Nabipoor et al. (2023)\cite{RN12} to include terms for censored patients and their covariance with other patients. The extended formula reduces to the original variance formula in the absence of censoring and adds additional terms to reflect the dependence introduced by estimating the event-weighted survival of censored subjects using observed event probabilities from non-censored patients. However, simulation results demonstrated that the resulting confidence intervals were consistently anti-conservative, with empirical coverage below the nominal 95\% level across all scenarios investigated. Similarly, the empirical Type I error under the null exceeded the nominal level (0.079 with censoring and 0.070 without censoring).

Importantly, this underestimation was observed both with and without censoring and did not diminish as sample size increased. Further investigation demonstrated that the inflated Type I error was attributable to the variance estimator rather than bias in the proposed point estimator. When Monte Carlo standard errors were used in place of the estimated standard errors, the empirical Type I error was close to nominal (0.050 with censoring and 0.051 without censoring). In a simplified setting with a single event type assigned a weight of one, the proposed WCE point estimator reduces to the traditional Kaplan–Meier (KM) estimator, whereas its variance does not reduce to Greenwood's variance. Instead, the proposed variance is systematically smaller than or equal to Greenwood's variance, even in the absence of censoring, with the discrepancy increasing as the number of events accumulates over follow-up. This behavior reflects a limitation of the original individual-level WCE variance formulation rather than an issue specific to incorporating censoring. 

The primary objective of the present work was to extend the existing individual-level WCE framework to accommodate incomplete follow-up. Future research will reframe the WCE within a traditional survival framework. Specifically, we intend to investigate a formulation based on a cumulative product of group-level weighted hazards, rather than averaging individual event-weighted survival estimates across subjects. In this framework, the variance estimator takes a Greenwood-type form that reduces exactly to the Greenwood variance of the Kaplan–Meier estimator when death is the only event type considered. Correcting the existing variance underestimation is an important priority for subsequent methodological development.

The current WCE framework evaluates treatment differences using pointwise comparisons of event-weighted survival at prespecified time points. Developing a global hypothesis testing procedure analogous to the log-rank test is an important direction for future research. Such a procedure would allow comparisons of the entire event-weighted survival curves and may provide a more comprehensive approach to evaluating treatment effects.

The WCE framework has several advantages: (1) it incorporates all observed, different type or recuring, events at the time of event as the event-weighted survival is computed at every time point; (2) it utilized the relative magnitudes in terms of the importance among events, rather than just ordinal ranking, providing a way to utilize finer clinical opinion or even patient preferences; (3) it is visually intuitive as it has a Kaplan-Meier-like form even though it may not be a survival function of a random variable due to incorporation of external weights.

We have shown that our proposed event-weighted survival estimate with censoring is consistent with the true event-weighted survival function in our simulation studies. The assumption of non-informative censoring also may not hold in all clinical settings, which could impact the bias of the proposed estimator and validity of inference. Further, the current WCE framework is designed for time-to-event outcomes and does not directly accommodate non-time-to-event endpoints that may be incorporated into other hierarchical approaches, such as win statistics. Extending the framework to accommodate additional outcome types is another potential direction for future research.

There are two other existing weighting methods. Ozga and Rauch (2022)\cite{RN13} mentioned that Wei (1984)\cite{RN22}’s approach can be easily employed to use weights on the cause-specific hazard ratio, but it is only applicable to recurrent events of the same type. Rauch et al. (2018)\cite{RN23} and Ozga and Rauch (2019)\cite{RN18} can handle both recurrent and different types of events using a ratio of weighted hazards as an estimand. While these approaches have theoretical bases, neither provides an intuitive visualization like the WCE approach. Ozga and Rauch (2022)\cite{RN13} criticized the WCE approach for not having a theoretical model underlying the event-weighted survival. Our proposed theoretical model directly addressed this criticism. 

The WCE approach depends on the pre-specified weights that are determined outside of the trial. These weights are typically determined by Delphi panel or patient preference. In the case where weights are derived from patient preferences, the resulting treatment effect is more closely aligned with clinically meaningful benefit and can reflect the relative value patients place on different clinical outcomes when comparing overall disease burden (see patient preference weights applied in atrial fibrillation trial in Shoji et al., 2026\cite{RN20}). It is possible that Delphi panel weights may be different from weights derived from patient preference; these weights are population based and may also vary by subgroups. One may need to establish consensus weight repositories for different populations and diseases and need to promote the ability to re-analyze the data with different weights, either supplied by any specific subject or by policy makers. While choosing what weights to use in trial analyses is outside the scope of this paper, we want to emphasize that once the weights are chosen, the WCE approach promotes the transparency of the analyses by explicitly spelling out the weights on different types of events. Existing approaches, such as time-to-first event analyses and win statistics, implicitly encode assumptions about the relative importance of clinical events, even when explicit weights are not specified. It is well-known that time-to-first event approach treats all events equally likely, effectively assigning a weight of one for all types of events. Similarly, in the win-statistics framework, a win is a win; therefore, it does not matter whether a win occurs at the first prioritized endpoint or at the last prioritized endpoint. This implies equal weight assignment for different types of wins. The WCE approach offers an extension of traditional composite endpoints through user-based valuation of event types and inclusion of recurrent events into an explicit and clinically meaningful weighted framework.

\section{Acknowledgements}
This re-search is also supported by the Duke Clinical Research Institute Biostatistics and Data Science Research Fund.

\section{Funding}
Caroline Falvey is supported by the National Heart, Lung, And Blood Institute of the National Institutes of Health under Award Number T32HL079896. The content is solely the responsibility of the authors and does not necessarily represent the official views of the National Institutes of Health. This research is also supported by the Duke Clinical Research Institute Biostatistics and Data Science Research Fund.

\section{Data Availability Statement}
Clinical data used in this paper are not publicly available but can be requested from the trials’ sponsors.

\section{Software}
The R package wcep has been updated to implement the proposed methodology and is available at the Sarah Rathwell’s Github page: \url{https://github.com/sarah-0k/wcep}

\newpage
\bibliography{ref}
\newpage

\section{Appendix: Proof of Variance}
\setlength{\parindent}{0pt}

\noindent Let $t_0=0<t_1<...<t_j<...<t_J$ and suppose that $K$ possible types of events can occur for each subject at each distinct time $t_j$. Let $w_k$ be the weighted damage to life from the $k^{th}$ type of event, $0<w_k\le1, k=1,..., K$. Define at time $t_j$, for $i=1,...,n_a$ in group $a$:

$$\omega_{aij} = \left\{ \begin{array}{r}
\sum_{k = 1}^{K}{w_{k}E_{aijk\ }\ \ \ \ \text{if subject}\ i\text{ is not censored prior to} \ t_{j}} \\
\sum_{k = 1}^{K}{w_{k}{\widehat{p}}_{ajk}}\ \ \ \ \ \ \ \ \  \ \ \ \text{if subject} \ i\ \text{is censored prior to} \ t_{j}
\end{array} \right.\ $$

\noindent where $E_{aijk}$ is an indicator variable if subject $i$ in group $a$ had the $k^{th}$ type of event at time $t_j$ and $\hat{p}_{ajk}$ is the estimated proportion of the $k^{th}$ event at time $t_j$ among the $n^*_{aj}$ patients alive and not censored prior to $t_j$ in group $a$, $\hat{p}_{ajk}= \frac{e_{ajk}}{n^*_{aj}}$. We have $E\left(\boldsymbol{E}_{aij}\right) = \boldsymbol{P}_{aj}$, $E\left(\boldsymbol{\hat{P}}_{aj}\right) = \boldsymbol{P}_{aj}$, $Var\left(\boldsymbol{E}_{aij}\right) = diag\left(\boldsymbol{P}_{aj}\right) - \boldsymbol{P}_{aj}\boldsymbol{P}_{aj}^\top$, and $Var\left(\boldsymbol{\hat{P}}_{aj}\right) = diag\left(\boldsymbol{P}_{aj}\right) - \boldsymbol{P}_{aj}\boldsymbol{P}_{aj}^\top/n^*_{aj}$.

The weighted survival for subject $i$ is $S_{ai}\left(t_j\right) = \prod_{l \le j}\left(1-\omega_{ail}\right)$. Let $d_{aj}$ be the total number of weighted reduction of lives due to events at event time $t_j$ and $n_{aj}$ be the number of weighted lives at risk immediately prior to the event time $t_j$. Then the weighted survival function at event time $t_j$ is:

$$\hat{S}_a\left(t_j\right) = \prod_{m\le j}\left(1-\frac{d_{am}}{n_{am}}\right) = \frac{1}{n_a}\sum_{i=1}^{n_a}S_{ai}\left(t_j\right)$$

Denote $S_a\left(t_j\right) = E\left(\hat{S}_a\left(t_{j}\right)\right) = E\left(S_{ai}\left(t_{j}\right)\right)$. We derive $Var\left(\hat{S}_a\left(t_j\right)\right)$ by the delta method, following the derivation in the appendix of Nabipoor et al. (2023)\cite{RN12}.\\

For a function $f\left(X\right)$ of a random variable $X$ with first derivative $f'$ and $c$ close to $E\left(X\right)$, we have the following approximation by Taylor expansion:
\begin{equation}
    Var\left(f\left(X\right)\right) \approx f'\left(c\right)^2Var\left(X\right) \tag{1}
\end{equation}

Let $c_{aj}$ be the number of subjects censored prior to time $t_j$ in group $a$ with censoring times before $t_j$, i.e., $t_{l_1},...,t_{l_{c_{aj}}}<t_j$. Without loss of generality, we sort all patients who are censored prior to time $t_j$ in order of increasing censoring time. For a patient $i$ who is not censored by $t_j$, we set $t_{l_i} = t_j$. Subjects are independent of each other, so there is no covariance between non-censored patients.

Therefore, the variance of the estimated weighted survival function is:
\begin{align}
    Var\left(\hat{S}_a\left(t_j\right)\right) &= Var\left(\frac{1}{n_a}\sum_{i=1}^{n_a}S_{ai}\left(t_j\right)\right)\nonumber \\
    &= \frac{1}{n_a^2}\left(\sum_{i=c_{aj}+1}^{n_a} Var\left(S_{ai}\right) + \sum_{i=1}^{c_{aj}}Var\left(S_{ai}\right)  + 2Cov\left(\sum_{i=1}^{c_{aj}}S_{ai}\left(t_j\right), \sum_{i=c_{aj}+1}^{n_a}S_{ai}\left(t_j\right)\right)\nonumber\right.\\
    &\qquad\qquad\left.+ 2Cov\left(\sum_{i=1}^{c_{aj}}S_{ai}\left(t_j\right), \sum_{i'=i+1}^{c_{aj}}S_{ai'}\left(t_j\right)\right)\right)\nonumber \\
    &= \frac{1}{n_a^2}\left(\textbf{term 1} + \textbf{term 2} +2\cdot\textbf{term 3} +2\cdot\textbf{term 4} \right)
\end{align}

We will derive each term above to estimate $Var\left(\hat{S}_a\left(t_j\right)\right)$. For brevity, let $A_{al} = \frac{1}{\left(1-\boldsymbol{W}^\top \boldsymbol{P}_{al}\right)^2}$, \\$D_{al} = \boldsymbol{W}^\top \left[diag\left(\boldsymbol{P}_{al}\right) - \boldsymbol{P}_{al}\boldsymbol{P}_{al}^\top\right]\boldsymbol{W}$, and $M_{al} = A_{al}D_{al}$.

\subsection{Term 1}
Using Taylor expansion from equation (1), define $f\left(X\right) = log\left(X\right)$ with $X = 1-\omega_{aij}$ and $c = E\left(1-\omega_{aij}\right) = 1-\sum^K_{k=1}w_k p_{ajk} = 1-\boldsymbol{W}^\top \boldsymbol{P}_{aj}$ with $\boldsymbol{W} = \left(w_1,...,w_K\right)^\top$ and $\boldsymbol{P}_{aj} = \left(p_{aj1},...,p_{ajK}\right)^\top$. We have:

\begin{align*}
    log\left(S_{ai}\left(t_j\right)\right) &= \sum_{l = 1}^{j}{\log\left( 1 - \omega_{ail\ } \right)}\\
    &\approx \sum_{l = 1}^{j}\left[\log\left(1-\boldsymbol{W}^\top \boldsymbol{P}_{al}\right)-\frac{1}{1-\boldsymbol{W}^\top \boldsymbol{P}_{al}}\left(\omega_{ail} - \boldsymbol{W}^\top \boldsymbol{P}_{al}\right)\right]
\end{align*}

For a given subject $i$ in group $a$ who is not censored prior to $t_j$, we have:
\begin{align}
Var\left(log\left(S_{ai}\left(t_j\right)\right)\right) &\approx \sum_{l=1}^{j} \frac{1}{\left(1-\boldsymbol{W}^\top \boldsymbol{P}_{al}\right)^2} Var\left(\omega_{ail} - \boldsymbol{W}^\top \boldsymbol{P}_{al}\right)\nonumber\\
&= \sum_{l=1}^{j} \frac{1}{\left(1-\boldsymbol{W}^\top \boldsymbol{P}_{al}\right)^2} \boldsymbol{W}^\top \left[diag\left(\boldsymbol{P}_{al}\right) - \boldsymbol{P}_{al}\boldsymbol{P}_{al}^\top\right]\boldsymbol{W}\nonumber\\
&= \sum_{l=1}^{j} M_{al}
\end{align}

For a given subject $i$ in group $a$ who is censored after $t_{l_i-1}$ but prior to $t_{l_i}<t_j$, we have:
\begin{align}
Var\left(log\left(S_{ai}\left(t_j\right)\right)\right) &\approx \sum_{l=1}^{l_i-1}\frac{1}{\left(1-\boldsymbol{W}^\top \boldsymbol{P}_{al}\right)^2} \boldsymbol{W}^\top \left[diag\left(\boldsymbol{P}_{al}\right) - \boldsymbol{P}_{al}\boldsymbol{P}_{al}^\top\right]\boldsymbol{W} \nonumber \\
&+ \sum_{l=l_i}^{j}\frac{1}{\left(1-\boldsymbol{W}^\top \boldsymbol{P}_{al}\right)^2} \boldsymbol{W}^\top \left[diag\left(\boldsymbol{P}_{al}\right) - \boldsymbol{P}_{al}\boldsymbol{P}_{al}^\top\right]\boldsymbol{W}/n^*_{al}\nonumber\\
&= \sum_{l=1}^{l_i-1} \left(M_{al}\right) + \sum_{l=l_i}^{j}\left(M_{al}/n^*_{al}\right)
\end{align}

where $n^*_{aj}$ is the number alive and not censored prior to $t_j$ in group $a$.

Applying (1) again for $f\left(X\right) = e^X$ with $X = \log\left(S_{ai}\left(t_j\right)\right)$. We have:
$$Var\left(S_{ai}\left(t_j\right)\right)\approx S_{a}\left(t_j\right)^2 Var\left(\log\left(S_{ai}\left(t_j\right)\right)\right)$$

\textbf{Term 1} is the variance for subjects not censored by $t_j$, so by (3):

\begin{align*}
\sum_{i=c_{aj}+1}^{n_a} Var\left(S_{ai}\right) &= \sum_{i=c_{aj}+1}^{n_a}S_{a}\left(t_j\right)^2 Var\left(\log\left(S_{ai}\left(t_j\right)\right)\right)\\
&= \sum_{i=c_{aj}+1}^{n_a}S_{a}\left(t_j\right)^2 \sum_{l=1}^{j} M_{al}\\
&= \textbf{term 1}
\end{align*}

\subsection{Term 2}
For patients who are censored prior to time $t_j$, by (1) and (4), we have:

\begin{align*}
    \sum_{i=1}^{c_{aj}}Var\left(S_{ai}\right)&= \sum_{i=1}^{c_{aj}}S_{a}\left(t_j\right)^2 Var\left(\log\left(S_{ai}\left(t_j\right)\right)\right)\\
    &= \sum_{i=1}^{c_{aj}}S_{a}\left(t_j\right)^2 \left(\sum_{l=1}^{l_i-1} \left(M_{al}\right) + \sum_{l=l_i}^{j}\left(M_{al}/n^*_{al}\right)\right)\\
    &=\textbf{term 2}
\end{align*}

where $t_{l_i}< t_j$ denotes the censoring time for patient $i$.

\subsection{Term 3}
$\textbf{Term 3}$ is the covariance between censored patients and non-censored patients: $Cov\left(\sum_{i=1}^{c_{aj}}S_{ai}\left(t_j\right), \sum_{i=c_{aj}+1}^{n_a}S_{ai}\left(t_j\right)\right)$. We first calculate $Cov\left(\log\left(S_{ai}(t_j)\right),\log\left(S_{ai'}(t_j)\right)\right)$, denoted by $\textbf{(3A)}$, and then apply the multivariate delta method, denoted by $\textbf{(3B)}$. For any two subjects $i$, $i'$, in group $a$, where subject $i$ is censored at time $t_{l_i}$ before $t_j$ and subject $i'$ is not censored before $t_j$, we have:

\begin{align*}
Cov\left(\log\left(S_{ai}(t_j)\right),\log\left(S_{ai'}(t_j)\right)\right)
&\approx Cov\left( \sum_{l=1}^{j}\left[\log\left(1-\boldsymbol{W}^\top\boldsymbol{P}_{al}\right)-\sqrt{A_{al}}\left(\omega_{ail}-\boldsymbol{W}^\top\boldsymbol{P}_{al}\right)\right], \right. \\ 
&\qquad \qquad \left. \sum_{l=1}^{j}\left[\log\left(1-\boldsymbol{W}^\top\boldsymbol{P}_{al}\right)-\sqrt{A_{al}}\left(\omega_{ai'l}-\boldsymbol{W}^\top\boldsymbol{P}_{al}\right)\right] \right) \\
&= Cov\left(\sum_{l=l_i}^{j}\sqrt{A_{al}}\left(\omega_{ail}-\boldsymbol{W}^\top\boldsymbol{P}_{al}\right),\right.\left.\sum_{l=l_i}^{j}\sqrt{A_{al}}\left(\omega_{ai'l}-\boldsymbol{W}^\top\boldsymbol{P}_{al}\right)\right)\\
&= Cov\left(\sum_{l=l_i}^{j}\sqrt{A_{al}}\left(\sum_{k=1}^{K}w_k\hat{p}_{ailk}-\boldsymbol{W}^\top\boldsymbol{P}_{al}\right), \sum_{l=l_i}^{j}\sqrt{A_{al}}\left(\sum_{k=1}^{K}w_kE_{ai'lk}-\boldsymbol{W}^\top\boldsymbol{P}_{al}\right)\right)\\
&= \sum_{l=l_i}^{j}A_{al}Cov\left(\sum_{k=1}^{K}w_k\sum_{h=1}^{n_{al}^{*}}\frac{E_{ahlk}}{n_{al}^{*}}-\boldsymbol{W}^\top\boldsymbol{P}_{al},\right.\left.\sum_{k=1}^{K}w_kE_{ai'lk}-\boldsymbol{W}^\top\boldsymbol{P}_{al}\right)\\
&= \sum_{l=l_i}^{j}A_{al}E\left[\left(\sum_{k=1}^{K}w_k\sum_{h=1}^{n_{al}^{*}}\frac{E_{ahlk}}{n_{al}^{*}}-\boldsymbol{W}^\top\boldsymbol{P}_{al}\right)\left(\sum_{k=1}^{K}w_kE_{ai'lk}-\boldsymbol{W}^\top\boldsymbol{P}_{al}\right)\right]\\
&= \sum_{l=l_i}^{j}A_{al}\left(\sum_{k=1}^{K}\sum_{k'=1}^{K}w_kw_{k'}\frac{1}{n_{al}^{*}}E\left[(E_{ai'lk'}-p_{alk'})(E_{ai'lk'}-p_{alk'})\right]\right)\\
&= \sum_{l=l_i}^{j}\frac{1}{n_{al}^{*}}M_{al}\\
&= \textbf{(3A)} \refstepcounter{equation}\tag{\theequation}
\end{align*}

Using multivariate delta method $\textbf{(3B)}$ on covariance on functions $f\left( X\right)=e^X$ with $X=\log\left(S_{ai}\left(t_j\right)\right)$ and $g\left(X\right)=e^X$ with $X=\log\left(S_{ai'}\left(t_j\right)\right)$ with equation (5), we have:

\begin{align*}
Cov\left( \sum_{i=1}^{c_{aj}}S_{ai}\left( t_j\right), \sum_{i'=c_{aj}+1}^{n_{a}}S_{ai'}\left( t_j\right)\right)&= \sum_{i=1}^{c_{aj}} \sum_{i'=c_{aj}+1}^{n_a} Cov(S_{ai}(t_j), S_{ai'}(t_j)) \\
&\approx \sum_{i=1}^{c_{aj}} \sum_{i'=c_{aj}+1}^{n_a} E\left[S_{ai}(t_j)\right]E\left[S_{ai'}(t_j) \right]Cov\left(\log\left(S_{ai}(t_j)\right), \log\left(S_{ai'}(t_j)\right)\right) \\
&= \sum_{i=1}^{c_{aj}} \sum_{i'=c_{aj}+1}^{n_a} S_{a}(t_j)^2 \sum_{l=l_i}^{j} \frac{1}{n_{al}^*} M_{al}\\
&= \textbf{term 3}
\end{align*}

\subsection{Term 4}

$\textbf{Term 4}$ is the covariance between two patients who are both censored by time $t_j$: 
$\sum_{i=1}^{c_{aj}}\sum_{i'=i+1}^{c_{aj}}Cov\left( S_{ai}\left( t_j\right), S_{ai'}\left( t_j\right)\right)$. We first calculate $Cov\left(\log\left(S_{ai}(t_j)\right),\log\left(S_{ai'}(t_j)\right)\right)$, denoted by $\textbf{(4A)}$, and then use the multivariate delta method, denoted by $\textbf{(4B)}$. Let patient $i$ be censored prior to patient $i'$, i.e., $0=t_0<t_{l_i}<t_{l_{i'}}<t_j<t_J$. As above for \textbf{term 3}, we expand the covariance term for censored patients:

\begin{align*}
Cov \left( \log\left(S_{ai}(t_j)\right), \log\left(S_{ai'}(t_j)\right) \right) 
&\approx Cov\left( \sum_{l=1}^{j} \left[ \log(1 - \boldsymbol{W}^T\boldsymbol{P}_{al}) - \sqrt{A_{al}} (\omega_{ail}  - \boldsymbol{W}^T\boldsymbol{P}_{al}) \right], \right.\\
&\qquad\qquad \left.\sum_{l=1}^{j} \left[ \log(1 - \boldsymbol{W}^T\boldsymbol{P}_{al}) - \sqrt{A_{al}} (\omega_{ai'l} - \boldsymbol{W}^T\boldsymbol{P}_{al}) \right] \right) \\
&= Cov\left( \sum_{l=1}^{l_i-1} \sqrt{A_{al}} (\omega_{ail} - \boldsymbol{W}^T\boldsymbol{P}_{al}) + \sum_{l=l_i}^{l_{i'}-1} \sqrt{A_{al}} (\omega_{ail} - \boldsymbol{W}^T\boldsymbol{P}_{al}) \right.\\
&\qquad\qquad  + \sum_{l=l_{i'}}^{j} \sqrt{A_{al}} (\omega_{ail} - \boldsymbol{W}^T\boldsymbol{P}_{al}), \sum_{l=1}^{l_i-1} \sqrt{A_{al}} (\omega_{ai'l} - \boldsymbol{W}^T\boldsymbol{P}_{al})\\
&\qquad\qquad + \left.\sum_{l=l_i}^{l_{i'}-1} \sqrt{A_{al}} (\omega_{ai'l} - \boldsymbol{W}^T\boldsymbol{P}_{al})  + \sum_{l=l_{i'}}^{j} \sqrt{A_{al}} (\omega_{ai'l} - \boldsymbol{W}^T\boldsymbol{P}_{al}) \right) 
\end{align*}

In the above covariance expansion, the first summation in both covariance terms denotes
the time points before either patient is censored ($l=1,...,l_i-1$), the second summation
denotes the time points after patient $i$ is censored but before patient $i'$ is censored ($l=l_i,...,l_{i'}-1$), and the third summation denotes the time points after both patients are censored through time $t_j$ ($l = l_{i'},...,j$). The covariance of the two log weighted survivals expands into nine covariances. Covariances between different time periods are zero since we assume events are independent. In the period $l < l_i$, both subjects are observed and independent, so the covariance is zero. Therefore, only covariances within the second and third periods remain:

\begin{align*}
Cov &\left( \log\left(S_{ai}(t_j)\right), \log\left(S_{ai'}(t_j)\right) \right) \\
&\approx Cov\left(\sum_{l=l_i}^{l_{i'}-1} \sqrt{A_{al}}(\omega_{ail}-\boldsymbol{W}^T\boldsymbol{P}_{al}), \sum_{l=l_i}^{l_{i'}-1} \sqrt{A_{al}}(\omega_{ai'l}-\boldsymbol{W}^T\boldsymbol{P}_{al})\right) \\
&+ Cov\left(\sum_{l=l_{i'}}^{j} \sqrt{A_{al}}(\omega_{ail}-\boldsymbol{W}^T\boldsymbol{P}_{al}), \sum_{l=l_{i'}}^{j} \sqrt{A_{al}}(\omega_{ai'l}-\boldsymbol{W}^T\boldsymbol{P}_{al})\right) \\
&= Cov\left(\sum_{l=l_i}^{l_{i'}-1} \sqrt{A_{al}}(\omega_{ail}-\boldsymbol{W}^T\boldsymbol{P}_{al}), \sum_{l=l_i}^{l_{i'}-1} \sqrt{A_{al}}(\omega_{ai'l}-\boldsymbol{W}^T\boldsymbol{P}_{al})\right) \\
&+ Var\left(\sum_{l=l_{i'}}^{j} \sqrt{A_{al}}(\omega_{ail}-\boldsymbol{W}^T\boldsymbol{P}_{al})\right)\\
&= \textbf{term C} + \textbf{term D}\\
&= \textbf{(4A)}
\end{align*}

We simplify $\textbf{term C}$, where the summation from $l=l_i,...,l_{i'}-1$ 1 sums over the time points where patient $i$ has already been censored but patient $i'$ has not yet been censored. 

\begin{align*}
&Cov \left(\sum_{l=l_i}^{l_{i'}-1} \sqrt{A_{al}}(\omega_{ail}-\boldsymbol{W}^T\boldsymbol{P}_{al}), \sum_{l=l_i}^{l_{i'}-1} \sqrt{A_{al}}(\omega_{ai'l}-\boldsymbol{W}^T\boldsymbol{P}_{al})\right) \\
&= \sum_{l=l_i}^{l_{i'}-1} A_{al} Cov\left(\left(\sum_{k=1}^{K} w_k \sum_{h=1}^{n_{al}^{*}} \frac{E_{ahlk}}{n_{al}^{*}} - \boldsymbol{W}^T\boldsymbol{P}_{al}\right), \left(\sum_{k=1}^{K} w_k E_{ai'lk}  - \boldsymbol{W}^T\boldsymbol{P}_{al}\right)\right) \\
&= \sum_{l=l_i}^{l_{i'}-1} A_{al} E \left( \left( \sum_{k=1}^K w_k \sum_{h=1}^{n_{al}^*}\left( \frac{E_{ahlk}}{n_{al}^*} - p_{alk}\right) \right) \left( \sum_{k=1}^K w_k E_{ai'lk}  - \boldsymbol{W}^T\boldsymbol{P}_{al} \right) \right) \\
&= \sum_{l=l_i}^{l_{i'}-1} A_{al} \sum_{k=1}^K \sum_{k'=1}^K w_k w_{k'} E \left[ \left( \sum_{h=1}^{n_{al}^*} \frac{E_{ahlk}}{n_{al}^*} - p_{alk} \right) (E_{ai'lk'} - p_{alk'}) \right] \\
&= \sum_{l=l_i}^{l_{i'}-1} A_{al} \sum_{k=1}^K \sum_{k'=1}^K w_k w_{k'} \frac{1}{n_{al}^*} E \left[ (E_{ai'lk} - p_{alk}) (E_{ai'lk'} - p_{alk'}) \right]\\
&= \sum_{l=l_i}^{l_{i'}-1} \frac{1}{n_{al}^*}M_{al}\\
&= \textbf{term C}
\end{align*}

which has the same form as  (5). The variance term in the equation above, denoted by \textbf{term D}, is the variance for a patient who has been censored by $t_{l_{i'}}$:

\begin{align*}
Var \left( \sum_{l=l_{i'}}^{j} \sqrt{A_{al}}(\omega_{ail}-\boldsymbol{W}^T\boldsymbol{P}_{al}) \right) &= \sum_{l=l_{i'}}^{j} A_{al} Var(\omega_{ail}-\boldsymbol{W}^T\boldsymbol{P}_{al}) \\
&= \sum_{l=l_{i'}}^{j} \frac{1}{n_{al}^*}M_{al}\\
&= \textbf{term D}
\end{align*}

Therefore, we can simplify:
\begin{align*}
Cov\left( \log\left(S_{ai}(t_j)\right), \log\left(S_{ai'}(t_j)\right) \right) 
&\approx \textbf{term C} + \textbf{term D}\\
&= \sum_{l=l_i}^{l_{i'}-1} \frac{1}{n_{al}^*}M_{al}  + \sum_{l=l_{i'}}^{j} \frac{1}{n_{al}^*}M_{al} \\
&= \sum_{l=l_i}^{j} \frac{1}{n_{al}^*}M_{al} \\
&= \textbf{(4A)} \refstepcounter{equation}\tag{\theequation}
\end{align*}

By multivariate delta method $\textbf{(4B)}$ on covariance on functions $f\left( X\right)=e^X$ with $X=\log \left(S_{ai}\left( t_j \right)\right)$ and $g(X) = e^X$ with $X = \log \left(S_{ai'}\left( t_j \right)\right)$ and (6), we have:

\begin{align*}
Cov\left( \sum_{i=1}^{c_{aj}}S_{ai}\left( t_j\right), \sum_{i'=i+1}^{c_{aj}}S_{ai'}\left( t_j\right)\right)&= \sum_{i=1}^{c_{aj}} \sum_{i'=i+1}^{c_{aj}} Cov(S_{ai}(t_j), S_{ai'}(t_j)) \\
&\approx \sum_{i=1}^{c_{aj}} \sum_{i'=i+1}^{c_{aj}} E\left[S_{ai}(t_j)\right]E\left[S_{ai'}(t_j) \right]Cov\left(\log\left(S_{ai}(t_j)\right), \log\left(S_{ai'}(t_j)\right)\right) \\
&= \sum_{i=1}^{c_{aj}} \sum_{i'=i+1}^{c_{aj}} S_{a}(t_j)^2 \sum_{l=l_i}^{j} \frac{1}{n_{al}^*} M_{al}\\
&=\textbf{term 4}
\end{align*}

\subsection{Final Result}
Substituting \textbf{terms 1-4} into (2), we have:
\begin{align*}
Var\left(\hat{S}_a(t_j)\right) &= \frac{1}{n_a^2} \left[  \sum_{i=c_{aj}+1}^{n_a} Var\left(S_{ai}\right) + \sum_{i=1}^{c_{aj}}Var\left(S_{ai}\right)  + 2Cov\left(\sum_{i=1}^{c_{aj}}S_{ai}\left(t_j\right), \sum_{i=c_{aj}+1}^{n_a}S_{ai}\left(t_j\right)\right)\right.\\
&\qquad\quad\left.+ 2Cov\left(\sum_{i=1}^{c_{aj}}S_{ai}\left(t_j\right), \sum_{i'=i+1}^{c_{aj}}S_{ai'}\left(t_j\right)\right)  \right]\\
&\approx \frac{1}{n_a^2} \left[ \sum_{i=c_{aj}+1}^{n_a}S_{a}\left(t_j\right)^2 \sum_{l=1}^{j} M_{al} + \sum_{i=1}^{c_{aj}}S_{a}\left(t_j\right)^2 \left(\sum_{l=1}^{l_i-1} \left(M_{al}\right) + \sum_{l=l_i}^{j}\left(M_{al}/n^*_{al}\right)\right)\right.\\
&\qquad\quad \left.+ 2\sum_{i=1}^{c_{aj}} \sum_{i'=c_{aj}+1}^{n_a} S_{a}(t_j)^2 \sum_{l=l_i}^{j} \frac{1}{n_{al}^*} M_{al} + 2\sum_{i=1}^{c_{aj}} \sum_{i'=i+1}^{c_{aj}} S_{a}(t_j)^2 \sum_{l=l_i}^{j} \frac{1}{n_{al}^*} M_{al}\right]\\
&= \frac{1}{n_a^2} \left[  \sum_{i=1}^{n_a} S_a(t_j)^2  \sum_{l=1}^{l_i-1} M_{al}  + \sum_{i=1}^{c_{aj}} {S}_a(t_j) ^2\sum_{l=l_i}^{j} \frac{1}{n_{al}^*} M_{al} + (n_a-c_{aj}) S_a(t_j) ^2  M_{aj} \right.\\
&\qquad\quad \left. + 2 \sum_{i=1}^{c_{aj}}  \sum_{i'=i+1}^{n_a}S_{a}(t_j)^2 \left[  \sum_{l=l_i}^{j} \frac{1}{n_{al}^*} M_{al} \right]\right]
\end{align*}

\begin{equation*}
\boxed{
  \begin{aligned}
    \therefore Var\left(\hat{S}_a(t_j)\right) &\approx \frac{1}{n_a^2} \left[ \sum_{i=1}^{n_a} S_a(t_j) ^2 \sum_{l=1}^{l_i-1} \frac{1}{\left(1-\boldsymbol{W}^\top \boldsymbol{P}_{al}\right)^2}\boldsymbol{W}^\top \left[diag\left(\boldsymbol{P}_{al}\right) - \boldsymbol{P}_{al}\boldsymbol{P}_{al}^\top\right]\boldsymbol{W}\right.\\
    &\qquad\quad+ \left.\sum_{i=1}^{c_{aj}} S_a(t_j) ^2\sum_{l=l_i}^{j}  \frac{1}{n_{al}^*\left(1-\boldsymbol{W}^\top \boldsymbol{P}_{al}\right)^2}\boldsymbol{W}^\top \left[diag\left(\boldsymbol{P}_{al}\right) - \boldsymbol{P}_{al}\boldsymbol{P}_{al}^\top\right]\boldsymbol{W} \right. \\
    &\qquad\quad  + S_a(t_j) ^2 \cdot  \frac{(n_a-c_{aj})}{\left(1-\boldsymbol{W}^\top \boldsymbol{P}_{aj}\right)^2}\boldsymbol{W}^\top \left[diag\left(\boldsymbol{P}_{aj}\right) - \boldsymbol{P}_{aj}\boldsymbol{P}_{aj}^\top\right]\boldsymbol{W}\\
    &\qquad\quad + \left.2 \sum_{i=1}^{c_{aj}} \sum_{i'=i+1}^{n_a}S_{a}(t_j)^2 \left[ \sum_{l=l_i}^{j} \frac{1}{n_{al}^*\left(1-\boldsymbol{W}^\top \boldsymbol{P}_{al}\right)^2}\boldsymbol{W}^\top \left[diag\left(\boldsymbol{P}_{al}\right) - \boldsymbol{P}_{al}\boldsymbol{P}_{al}^\top\right]\boldsymbol{W} \right]\right]
  \end{aligned}
}
\end{equation*}

To estimate $\widehat{Var}\left(\hat{S}_a(t_j)\right)$, we replace $S_a(t_j)^2$ in the expression above with $\hat{S}_a(t_j)^2$.

Alternatively, if we wish to express the variance under censoring as the variance from Nabipoor et al (2023) + \textit{extra terms}, we can write:

\begin{equation*}
\boxed{
  \begin{aligned}
    Var\left(\hat{S}_a(t_j)\right) &\approx \frac{1}{n_a^2} \left[ \sum_{i=c_{aj} + 1}^{n_a} S_a(t_j) ^2 \sum_{l=1}^{j} \frac{1}{\left(1-\boldsymbol{W}^\top \boldsymbol{P}_{al}\right)^2}\boldsymbol{W}^\top \left[diag\left(\boldsymbol{P}_{al}\right) - \boldsymbol{P}_{al}\boldsymbol{P}_{al}^\top\right]\boldsymbol{W}\right.\\
    &\qquad\quad+ \left.\sum_{i=1}^{c_{aj}} S_a(t_j) ^2\left[\sum_{l=1}^{l_i-1}  \frac{1}{\left(1-\boldsymbol{W}^\top \boldsymbol{P}_{al}\right)^2}\boldsymbol{W}^\top \left[diag\left(\boldsymbol{P}_{al}\right) - \boldsymbol{P}_{al}\boldsymbol{P}_{al}^\top\right]\boldsymbol{W} \right.\right. \\
    &\qquad\qquad \qquad\qquad\qquad\left. \sum_{l=l_i}^{j}  \frac{1}{n_{al}^*\left(1-\boldsymbol{W}^\top \boldsymbol{P}_{al}\right)^2}\boldsymbol{W}^\top \left[diag\left(\boldsymbol{P}_{al}\right) - \boldsymbol{P}_{al}\boldsymbol{P}_{al}^\top\right]\boldsymbol{W}\right]\\
    &\qquad\quad + \left.2 \sum_{i=1}^{c_{aj}} \sum_{i'=i+1}^{n_a}S_{a}(t_j)^2 \left[ \sum_{l=l_i}^{j} \frac{1}{n_{al}^*\left(1-\boldsymbol{W}^\top \boldsymbol{P}_{al}\right)^2}\boldsymbol{W}^\top \left[diag\left(\boldsymbol{P}_{al}\right) - \boldsymbol{P}_{al}\boldsymbol{P}_{al}^\top\right]\boldsymbol{W} \right]\right]
  \end{aligned}
}
\end{equation*}

where this expression matches the variance from Nabipoor et al (2023) exactly when $c_{aj} = 0$

\newpage

\section{Supplemental Tables}

\makeatletter
\setlength{\@fptop}{0pt}
\setlength{\@fpsep}{8pt plus 2pt minus 2pt}
\setlength{\@fpbot}{0pt plus 1fil}
\makeatother

\begin{table}[ht]
\centering
\resizebox{\textwidth}{!}{%
\arrayrulecolor{gridgray}
\begin{tabular}{|>{\centering\arraybackslash}m{2.5cm}|>{\centering\arraybackslash}m{1.5cm}|>{\centering\arraybackslash}m{1.6cm}|>{\centering\arraybackslash}m{2.9cm}|>{\centering\arraybackslash}m{1.2cm}|>{\centering\arraybackslash}m{1.4cm}|>{\centering\arraybackslash}m{1.1cm}|>{\centering\arraybackslash}m{1.2cm}|>{\centering\arraybackslash}m{1.7cm}|>{\centering\arraybackslash}m{1.8cm}|}
\hline
\multicolumn{10}{|c|}{\textbf{Table S1. Supplemental Simulation Results at Day 45 for Supplemental Scenarios Investigating Varying Sample Size}} \\
\hline
\rowcolor{headergray}
\textbf{Scenario} & \textbf{Sample Size per Arm} & \textbf{Censoring Rate} & \textbf{TTE Distributions} & $\boldsymbol{S_{45}}$ & \textbf{|Bias|* 100} & \textbf{CP} & \textbf{RMSE} & \textbf{Power with Censoring} & \textbf{Power without Censoring} \\
\hline
 & 100 & & & 0.895 & 0.092 & 0.903 & 0.031 & 0.079 & 0.065 \\
\cline{2-2}\cline{5-10}
 & \cellcolor{rowgray}250 & & & \cellcolor{rowgray}0.895 & \cellcolor{rowgray}0.002 & \cellcolor{rowgray}0.921 & \cellcolor{rowgray}0.019 & \cellcolor{rowgray}0.085 & \cellcolor{rowgray}0.070 \\
\cline{2-2}\cline{5-10}
 & 500 & & & 0.895 & 0.024 & 0.919 & 0.013 & 0.096 & 0.079 \\
\cline{2-2}\cline{5-10}
 & \cellcolor{rowgray}1000 & & & \cellcolor{rowgray}0.895 & \cellcolor{rowgray}0.023 & \cellcolor{rowgray}0.922 & \cellcolor{rowgray}0.010 & \cellcolor{rowgray}0.114 & \cellcolor{rowgray}0.099 \\
\cline{2-2}\cline{5-10}
 & 1500 & & & 0.895 & 0.017 & 0.924 & 0.008 & 0.132 & 0.125 \\
\cline{2-2}\cline{5-10}
\multirow{-6}{2.5cm}{\centering\textbf{Scenario 5: Vary Sample Size (Gamma)}} & \cellcolor{rowgray}2000 & \multirow{-6}{*}{0.5} & \multirow{-6}{2.9cm}{\centering Death: Gamma \\ Shock: Gamma \\ CHF: Gamma} & \cellcolor{rowgray}0.895 & \cellcolor{rowgray}0.016 & \cellcolor{rowgray}0.925 & \cellcolor{rowgray}0.007 & \cellcolor{rowgray}0.160 & \cellcolor{rowgray}0.145 \\
\hline
 & 100 & & & 0.932 & 0.016 & 0.887 & 0.025 & 0.351 & 0.356 \\
\cline{2-2}\cline{5-10}
 & \cellcolor{rowgray}250 & & & \cellcolor{rowgray}0.932 & \cellcolor{rowgray}0.030 & \cellcolor{rowgray}0.907 & \cellcolor{rowgray}0.016 & \cellcolor{rowgray}0.677 & \cellcolor{rowgray}0.701 \\
\cline{2-2}\cline{5-10}
 & 500 & & & 0.932 & 0.008 & 0.923 & 0.011 & 0.911 & 0.938 \\
\cline{2-2}\cline{5-10}
 & \cellcolor{rowgray}1000 & & & \cellcolor{rowgray}0.932 & \cellcolor{rowgray}0.003 & \cellcolor{rowgray}0.927 & \cellcolor{rowgray}0.008 & \cellcolor{rowgray}0.996 & \cellcolor{rowgray}0.998 \\
\cline{2-2}\cline{5-10}
 & 1500 & & & 0.932 & 0.004 & 0.927 & 0.007 & 1.000 & 1.000 \\
\cline{2-2}\cline{5-10}
\multirow{-6}{2.5cm}{\centering\textbf{Scenario 7: Vary Sample Size (Lognormal)}} & \cellcolor{rowgray}2000 & \multirow{-6}{*}{0.5} & \multirow{-6}{2.9cm}{\centering Death: Lognormal \\ Shock: Lognormal \\ CHF: Lognormal} & \cellcolor{rowgray}0.932 & \cellcolor{rowgray}0.007 & \cellcolor{rowgray}0.921 & \cellcolor{rowgray}0.006 & \cellcolor{rowgray}1.000 & \cellcolor{rowgray}1.000 \\
\hline
 & 100 & & & 0.809 & 0.054 & 0.917 & 0.037 & 0.277 & 0.280 \\
\cline{2-2}\cline{5-10}
 & \cellcolor{rowgray}250 & & & \cellcolor{rowgray}0.809 & \cellcolor{rowgray}0.053 & \cellcolor{rowgray}0.926 & \cellcolor{rowgray}0.023 & \cellcolor{rowgray}0.535 & \cellcolor{rowgray}0.550 \\
\cline{2-2}\cline{5-10}
 & 500 & & & 0.809 & 0.036 & 0.915 & 0.017 & 0.793 & 0.822 \\
\cline{2-2}\cline{5-10}
 & \cellcolor{rowgray}1000 & & & \cellcolor{rowgray}0.809 & \cellcolor{rowgray}0.010 & \cellcolor{rowgray}0.924 & \cellcolor{rowgray}0.012 & \cellcolor{rowgray}0.971 & \cellcolor{rowgray}0.980 \\
\cline{2-2}\cline{5-10}
 & 1500 & & & 0.809 & 0.001 & 0.918 & 0.010 & 0.998 & 0.999 \\
\cline{2-2}\cline{5-10}
\multirow{-6}{2.5cm}{\centering\textbf{Scenario 9: Sample Size (Weibull)}} & \cellcolor{rowgray}2000 & \multirow{-6}{*}{0.5} & \multirow{-6}{2.9cm}{\centering Death: Weibull \\ Shock: Weibull \\ CHF: Weibull} & \cellcolor{rowgray}0.809 & \cellcolor{rowgray}0.006 & \cellcolor{rowgray}0.917 & \cellcolor{rowgray}0.009 & \cellcolor{rowgray}1.000 & \cellcolor{rowgray}1.000 \\
\hline
 & 100 & & & 0.805 & 0.047 & 0.915 & 0.042 & 0.151 & 0.139 \\
\cline{2-2}\cline{5-10}
 & \cellcolor{rowgray}250 & & & \cellcolor{rowgray}0.805 & \cellcolor{rowgray}0.031 & \cellcolor{rowgray}0.918 & \cellcolor{rowgray}0.026 & \cellcolor{rowgray}0.250 & \cellcolor{rowgray}0.244 \\
\cline{2-2}\cline{5-10}
 & 500 & & & 0.805 & 0.005 & 0.924 & 0.019 & 0.392 & 0.408 \\
\cline{2-2}\cline{5-10}
 & \cellcolor{rowgray}1000 & & & \cellcolor{rowgray}0.805 & \cellcolor{rowgray}0.017 & \cellcolor{rowgray}0.924 & \cellcolor{rowgray}0.013 & \cellcolor{rowgray}0.643 & \cellcolor{rowgray}0.666 \\
\cline{2-2}\cline{5-10}
 & 1500 & & & 0.805 & 0.013 & 0.925 & 0.011 & 0.801 & 0.826 \\
\cline{2-2}\cline{5-10}
\multirow{-6}{2.5cm}{\centering\textbf{Scenario 12: Vary Censoring Rate (Mixed Distribution)}} & \cellcolor{rowgray}2000 & \multirow{-6}{*}{0.5} & \multirow{-6}{2.9cm}{\centering Death: Exponential \\ Shock: Gamma \\ CHF: Lognormal} & \cellcolor{rowgray}0.805 & \cellcolor{rowgray}0.019 & \cellcolor{rowgray}0.924 & \cellcolor{rowgray}0.009 & \cellcolor{rowgray}0.895 & \cellcolor{rowgray}0.919 \\
\hline
\end{tabular}%
}
\end{table}

\begin{table}[ht]
\centering
\resizebox{\textwidth}{!}{%
\arrayrulecolor{gridgray}
\begin{tabular}{|>{\centering\arraybackslash}m{2.5cm}|>{\centering\arraybackslash}m{1.5cm}|>{\centering\arraybackslash}m{1.6cm}|>{\centering\arraybackslash}m{2.9cm}|>{\centering\arraybackslash}m{1.2cm}|>{\centering\arraybackslash}m{1.4cm}|>{\centering\arraybackslash}m{1.1cm}|>{\centering\arraybackslash}m{1.2cm}|>{\centering\arraybackslash}m{1.7cm}|>{\centering\arraybackslash}m{1.8cm}|}
\hline
\multicolumn{10}{|c|}{\textbf{Table S2. Supplemental Simulation Results at Day 45 for Supplemental Scenarios Investigating Varying Censoring Rate}} \\
\hline
\rowcolor{headergray}
\textbf{Scenario} & \textbf{Sample Size per Arm} & \textbf{Censoring Rate} & \textbf{TTE Distributions} & $\boldsymbol{S_{45}}$ & \textbf{|Bias|* 100} & \textbf{CP} & \textbf{RMSE} & \textbf{Power with Censoring} & \textbf{Power without Censoring} \\
\hline
 & & 0.1 & & 0.895 & 0.026 & 0.937 & 0.009 & 0.100 & 0.099 \\
\cline{3-3}\cline{5-10}
 & & \cellcolor{rowgray}0.2 & & \cellcolor{rowgray}0.895 & \cellcolor{rowgray}0.024 & \cellcolor{rowgray}0.934 & \cellcolor{rowgray}0.009 & \cellcolor{rowgray}0.106 & \cellcolor{rowgray}0.099 \\
\cline{3-3}\cline{5-10}
 & & 0.3 & & 0.895 & 0.026 & 0.934 & 0.009 & 0.109 & 0.099 \\
\cline{3-3}\cline{5-10}
 & & \cellcolor{rowgray}0.4 & & \cellcolor{rowgray}0.895 & \cellcolor{rowgray}0.024 & \cellcolor{rowgray}0.925 & \cellcolor{rowgray}0.009 & \cellcolor{rowgray}0.112 & \cellcolor{rowgray}0.099 \\
\cline{3-3}\cline{5-10}
 & & 0.5 & & 0.895 & 0.023 & 0.922 & 0.010 & 0.114 & 0.099 \\
\cline{3-3}\cline{5-10}
 & & \cellcolor{rowgray}0.6 & & \cellcolor{rowgray}0.895 & \cellcolor{rowgray}0.023 & \cellcolor{rowgray}0.919 & \cellcolor{rowgray}0.010 & \cellcolor{rowgray}0.118 & \cellcolor{rowgray}0.099 \\
\cline{3-3}\cline{5-10}
 & & 0.7 & & 0.895 & 0.027 & 0.922 & 0.010 & 0.118 & 0.099 \\
\cline{3-3}\cline{5-10}
 & & \cellcolor{rowgray}0.8 & & \cellcolor{rowgray}0.895 & \cellcolor{rowgray}0.025 & \cellcolor{rowgray}0.917 & \cellcolor{rowgray}0.010 & \cellcolor{rowgray}0.120 & \cellcolor{rowgray}0.099 \\
\cline{3-3}\cline{5-10}
\multirow{-9}{2.5cm}{\centering\textbf{Scenario 6: Vary Censoring Rate (Gamma)}} & \multirow{-9}{*}{1000} & 0.9 & \multirow{-9}{2.9cm}{\centering Death: Gamma \\ Shock: Gamma \\ CHF: Gamma} & 0.895 & 0.026 & 0.912 & 0.010 & 0.122 & 0.099 \\
\hline
 & & 0.1 & & 0.932 & 0.001 & 0.946 & 0.007 & 0.999 & 0.998 \\
\cline{3-3}\cline{5-10}
 & & \cellcolor{rowgray}0.2 & & \cellcolor{rowgray}0.932 & \cellcolor{rowgray}0.003 & \cellcolor{rowgray}0.944 & \cellcolor{rowgray}0.007 & \cellcolor{rowgray}0.998 & \cellcolor{rowgray}0.998 \\
\cline{3-3}\cline{5-10}
 & & 0.3 & & 0.932 & 0.003 & 0.935 & 0.007 & 0.997 & 0.998 \\
\cline{3-3}\cline{5-10}
 & & \cellcolor{rowgray}0.4 & & \cellcolor{rowgray}0.932 & \cellcolor{rowgray}0.004 & \cellcolor{rowgray}0.930 & \cellcolor{rowgray}0.008 & \cellcolor{rowgray}0.997 & \cellcolor{rowgray}0.998 \\
\cline{3-3}\cline{5-10}
 & & 0.5 & & 0.932 & 0.003 & 0.927 & 0.008 & 0.996 & 0.998 \\
\cline{3-3}\cline{5-10}
 & & \cellcolor{rowgray}0.6 & & \cellcolor{rowgray}0.932 & \cellcolor{rowgray}0.000 & \cellcolor{rowgray}0.923 & \cellcolor{rowgray}0.008 & \cellcolor{rowgray}0.995 & \cellcolor{rowgray}0.998 \\
\cline{3-3}\cline{5-10}
 & & 0.7 & & 0.932 & 0.003 & 0.919 & 0.008 & 0.994 & 0.998 \\
\cline{3-3}\cline{5-10}
 & & \cellcolor{rowgray}0.8 & & \cellcolor{rowgray}0.932 & \cellcolor{rowgray}0.001 & \cellcolor{rowgray}0.920 & \cellcolor{rowgray}0.008 & \cellcolor{rowgray}0.992 & \cellcolor{rowgray}0.998 \\
\cline{3-3}\cline{5-10}
\multirow{-9}{2.5cm}{\centering\textbf{Scenario 8: Vary Censoring Rate (Lognormal)}} & \multirow{-9}{*}{1000} & 0.9 & \multirow{-9}{2.9cm}{\centering Death: Lognormal \\ Shock: Lognormal \\ CHF: Lognormal} & 0.932 & 0.003 & 0.915 & 0.009 & 0.989 & 0.998 \\
\hline
 & & 0.1 & & 0.004 & 0.004 & 0.933 & 0.011 & 0.979 & 0.980 \\
\cline{3-3}\cline{5-10}
 & & \cellcolor{rowgray}0.2 & & \cellcolor{rowgray}0.007 & \cellcolor{rowgray}0.007 & \cellcolor{rowgray}0.930 & \cellcolor{rowgray}0.011 & \cellcolor{rowgray}0.978 & \cellcolor{rowgray}0.980 \\
\cline{3-3}\cline{5-10}
 & & 0.3 & & 0.011 & 0.011 & 0.929 & 0.011 & 0.976 & 0.980 \\
\cline{3-3}\cline{5-10}
 & & \cellcolor{rowgray}0.4 & & \cellcolor{rowgray}0.011 & \cellcolor{rowgray}0.011 & \cellcolor{rowgray}0.929 & \cellcolor{rowgray}0.011 & \cellcolor{rowgray}0.973 & \cellcolor{rowgray}0.980 \\
\cline{3-3}\cline{5-10}
 & & 0.5 & & 0.010 & 0.010 & 0.924 & 0.012 & 0.971 & 0.980 \\
\cline{3-3}\cline{5-10}
 & & \cellcolor{rowgray}0.6 & & \cellcolor{rowgray}0.014 & \cellcolor{rowgray}0.014 & \cellcolor{rowgray}0.924 & \cellcolor{rowgray}0.012 & \cellcolor{rowgray}0.968 & \cellcolor{rowgray}0.980 \\
\cline{3-3}\cline{5-10}
 & & 0.7 & & 0.011 & 0.011 & 0.920 & 0.012 & 0.964 & 0.980 \\
\cline{3-3}\cline{5-10}
 & & \cellcolor{rowgray}0.8 & & \cellcolor{rowgray}0.011 & \cellcolor{rowgray}0.011 & \cellcolor{rowgray}0.915 & \cellcolor{rowgray}0.012 & \cellcolor{rowgray}0.958 & \cellcolor{rowgray}0.980 \\
\cline{3-3}\cline{5-10}
\multirow{-9}{2.5cm}{\centering\textbf{Scenario 10: Vary Censoring Rate (Weibull)}} & \multirow{-9}{*}{1000} & 0.9 & \multirow{-9}{2.9cm}{\centering Death: Weibull \\ Shock: Weibull \\ CHF: Weibull} & 0.006 & 0.006 & 0.917 & 0.013 & 0.954 & 0.980 \\
\hline
 & & 0.1 & & 0.013 & 0.005 & 0.935 & 0.012 & 0.662 & 0.666 \\
\cline{3-3}\cline{5-10}
 & & \cellcolor{rowgray}0.2 & & \cellcolor{rowgray}0.014 & \cellcolor{rowgray}0.008 & \cellcolor{rowgray}0.931 & \cellcolor{rowgray}0.013 & \cellcolor{rowgray}0.658 & \cellcolor{rowgray}0.666 \\
\cline{3-3}\cline{5-10}
 & & 0.3 & & 0.010 & 0.012 & 0.927 & 0.013 & 0.651 & 0.666 \\
\cline{3-3}\cline{5-10}
 & & \cellcolor{rowgray}0.4 & & \cellcolor{rowgray}0.013 & \cellcolor{rowgray}0.014 & \cellcolor{rowgray}0.926 & \cellcolor{rowgray}0.013 & \cellcolor{rowgray}0.652 & \cellcolor{rowgray}0.666 \\
\cline{3-3}\cline{5-10}
 & & 0.5 & & 0.012 & 0.017 & 0.924 & 0.013 & 0.643 & 0.666 \\
\cline{3-3}\cline{5-10}
 & & \cellcolor{rowgray}0.6 & & \cellcolor{rowgray}0.012 & \cellcolor{rowgray}0.014 & \cellcolor{rowgray}0.921 & \cellcolor{rowgray}0.013 & \cellcolor{rowgray}0.640 & \cellcolor{rowgray}0.666 \\
\cline{3-3}\cline{5-10}
 & & 0.7 & & 0.018 & 0.011 & 0.921 & 0.013 & 0.633 & 0.666 \\
\cline{3-3}\cline{5-10}
 & & \cellcolor{rowgray}0.8 & & \cellcolor{rowgray}0.022 & \cellcolor{rowgray}0.018 & \cellcolor{rowgray}0.919 & \cellcolor{rowgray}0.014 & \cellcolor{rowgray}0.623 & \cellcolor{rowgray}0.666 \\
\cline{3-3}\cline{5-10}
\multirow{-9}{2.5cm}{\centering\textbf{Scenario 12: Vary Censoring Rate (Mixed Distribution)}} & \multirow{-9}{*}{1000} & 0.9 & \multirow{-9}{2.9cm}{\centering Death: Exponential \\ Shock: Gamma \\ CHF: Lognormal} & 0.016 & 0.025 & 0.917 & 0.014 & 0.608 & 0.666 \\
\hline
\end{tabular}%
}
\end{table}

\newpage

\begin{table}[htbp]
\centering
\setlength{\tabcolsep}{3pt}
\resizebox{\textwidth}{!}{%
\arrayrulecolor{gridgray}
\begin{tabular}{|>{\centering\arraybackslash}m{1.5cm}|>{\centering\arraybackslash}m{1.5cm}|>{\centering\arraybackslash}m{7.4cm}|>{\centering\arraybackslash}m{1.1cm}|>{\centering\arraybackslash}m{1.3cm}|>{\centering\arraybackslash}m{1.1cm}|>{\centering\arraybackslash}m{1.1cm}|>{\centering\arraybackslash}m{1.7cm}|>{\centering\arraybackslash}m{1.7cm}|}
\hline
\multicolumn{9}{|c|}{\textbf{Table S3. Complete Results for Simulation Scenario 4}} \\
\hline
\rowcolor{headergray}
\textbf{Sample Size per Arm} & \textbf{Censoring Rate} & \textbf{Hazard Ratios} & $\boldsymbol{S_{45}}$ & \textbf{|Bias|* 100} & \textbf{CP} & \textbf{RMSE} & \textbf{Power w/ Censoring} & \textbf{Power w/o Censoring} \\
\hline
 & & $HR_{Death} = 0.8,\ HR_{CHF} = 0.8,\ HR_{Shock} = 0.8$ & 0.716 & 0.010 & 0.919 & 0.013 & 0.878 & 0.898 \\
\cline{3-9}
 & & \cellcolor{rowgray}$HR_{Death} = 0.8,\ HR_{CHF} = 0.8,\ HR_{Shock} = 1$ & \cellcolor{rowgray}0.703 & \cellcolor{rowgray}0.029 & \cellcolor{rowgray}0.922 & \cellcolor{rowgray}0.013 & \cellcolor{rowgray}0.704 & \cellcolor{rowgray}0.724 \\
\cline{3-9}
 & & $HR_{Death} = 0.8,\ HR_{CHF} = 0.8,\ HR_{Shock} = 1.25$ & 0.689 & 0.011 & 0.917 & 0.013 & 0.399 & 0.403 \\
\cline{3-9}
 & & \cellcolor{rowgray}$HR_{Death} = 0.8,\ HR_{CHF} = 1,\ HR_{Shock} = 0.8$ & \cellcolor{rowgray}0.706 & \cellcolor{rowgray}0.001 & \cellcolor{rowgray}0.924 & \cellcolor{rowgray}0.013 & \cellcolor{rowgray}0.733 & \cellcolor{rowgray}0.764 \\
\cline{3-9}
 & & $HR_{Death} = 0.8,\ HR_{CHF} = 1,\ HR_{Shock} = 1$ & 0.694 & 0.017 & 0.920 & 0.013 & 0.488 & 0.506 \\
\cline{3-9}
 & & \cellcolor{rowgray}$HR_{Death} = 0.8,\ HR_{CHF} = 1,\ HR_{Shock} = 1.25$ & \cellcolor{rowgray}0.680 & \cellcolor{rowgray}0.016 & \cellcolor{rowgray}0.922 & \cellcolor{rowgray}0.013 & \cellcolor{rowgray}0.213 & \cellcolor{rowgray}0.207 \\
\cline{3-9}
 & & $HR_{Death} = 0.8,\ HR_{CHF} = 1.25,\ HR_{Shock} = 0.8$ & 0.694 & 0.009 & 0.916 & 0.013 & 0.505 & 0.521 \\
\cline{3-9}
 & & \cellcolor{rowgray}$HR_{Death} = 0.8,\ HR_{CHF} = 1.25,\ HR_{Shock} = 1$ & \cellcolor{rowgray}0.682 & \cellcolor{rowgray}0.001 & \cellcolor{rowgray}0.918 & \cellcolor{rowgray}0.013 & \cellcolor{rowgray}0.274 & \cellcolor{rowgray}0.270 \\
\cline{3-9}
 & & $HR_{Death} = 0.8,\ HR_{CHF} = 1.25,\ HR_{Shock} = 1.25$ & 0.668 & 0.002 & 0.918 & 0.013 & 0.102 & 0.089 \\
\cline{3-9}
 & & \cellcolor{rowgray}$HR_{Death} = 1,\ HR_{CHF} = 0.8,\ HR_{Shock} = 0.8$ & \cellcolor{rowgray}0.683 & \cellcolor{rowgray}0.005 & \cellcolor{rowgray}0.919 & \cellcolor{rowgray}0.013 & \cellcolor{rowgray}0.275 & \cellcolor{rowgray}0.277 \\
\cline{3-9}
 & & $HR_{Death} = 1,\ HR_{CHF} = 0.8,\ HR_{Shock} = 1$ & 0.671 & 0.006 & 0.919 & 0.013 & 0.118 & 0.110 \\
\cline{3-9}
 & & \cellcolor{rowgray}$HR_{Death} = 1,\ HR_{CHF} = 0.8,\ HR_{Shock} = 1.25$ & \cellcolor{rowgray}0.657 & \cellcolor{rowgray}0.012 & \cellcolor{rowgray}0.919 & \cellcolor{rowgray}0.013 & \cellcolor{rowgray}0.092 & \cellcolor{rowgray}0.077 \\
\cline{3-9}
 & & $HR_{Death} = 1,\ HR_{CHF} = 1,\ HR_{Shock} = 0.8$ & 0.673 & 0.037 & 0.919 & 0.013 & 0.152 & 0.139 \\
\cline{3-9}
 & & \cellcolor{rowgray}$\boldsymbol{HR_{Death} = 1,\ HR_{CHF} = 1,\ HR_{Shock} = 1}$ & \cellcolor{rowgray}0.662 & \cellcolor{rowgray}0.026 & \cellcolor{rowgray}0.919 & \cellcolor{rowgray}0.013 & \cellcolor{rowgray}\textbf{0.079} & \cellcolor{rowgray}\textbf{0.070} \\
\cline{3-9}
 & & $HR_{Death} = 1,\ HR_{CHF} = 1,\ HR_{Shock} = 1.25$ & 0.648 & 0.023 & 0.923 & 0.013 & 0.164 & 0.156 \\
\cline{3-9}
 & & \cellcolor{rowgray}$HR_{Death} = 1,\ HR_{CHF} = 1.25,\ HR_{Shock} = 0.8$ & \cellcolor{rowgray}0.662 & \cellcolor{rowgray}0.016 & \cellcolor{rowgray}0.913 & \cellcolor{rowgray}0.013 & \cellcolor{rowgray}0.081 & \cellcolor{rowgray}0.073 \\
\cline{3-9}
 & & $HR_{Death} = 1,\ HR_{CHF} = 1.25,\ HR_{Shock} = 1$ & 0.650 & 0.034 & 0.916 & 0.013 & 0.146 & 0.136 \\
\cline{3-9}
 & & \cellcolor{rowgray}$HR_{Death} = 1,\ HR_{CHF} = 1.25,\ HR_{Shock} = 1.25$ & \cellcolor{rowgray}0.637 & \cellcolor{rowgray}0.000 & \cellcolor{rowgray}0.916 & \cellcolor{rowgray}0.013 & \cellcolor{rowgray}0.331 & \cellcolor{rowgray}0.335 \\
\cline{3-9}
 & & $HR_{Death} = 1.25,\ HR_{CHF} = 0.8,\ HR_{Shock} = 0.8$ & 0.646 & 0.001 & 0.914 & 0.014 & 0.168 & 0.172 \\
\cline{3-9}
 & & \cellcolor{rowgray}$HR_{Death} = 1.25,\ HR_{CHF} = 0.8,\ HR_{Shock} = 1$ & \cellcolor{rowgray}0.635 & \cellcolor{rowgray}0.011 & \cellcolor{rowgray}0.918 & \cellcolor{rowgray}0.014 & \cellcolor{rowgray}0.365 & \cellcolor{rowgray}0.370 \\
\cline{3-9}
 & & $HR_{Death} = 1.25,\ HR_{CHF} = 0.8,\ HR_{Shock} = 1.25$ & 0.621 & 0.013 & 0.912 & 0.014 & 0.650 & 0.673 \\
\cline{3-9}
 & & \cellcolor{rowgray}$HR_{Death} = 1.25,\ HR_{CHF} = 1,\ HR_{Shock} = 0.8$ & \cellcolor{rowgray}0.637 & \cellcolor{rowgray}0.026 & \cellcolor{rowgray}0.917 & \cellcolor{rowgray}0.014 & \cellcolor{rowgray}0.322 & \cellcolor{rowgray}0.321 \\
\cline{3-9}
 & & $HR_{Death} = 1.25,\ HR_{CHF} = 1,\ HR_{Shock} = 1$ & 0.625 & 0.009 & 0.910 & 0.014 & 0.563 & 0.582 \\
\cline{3-9}
 & & \cellcolor{rowgray}$HR_{Death} = 1.25,\ HR_{CHF} = 1,\ HR_{Shock} = 1.25$ & \cellcolor{rowgray}0.612 & \cellcolor{rowgray}0.001 & \cellcolor{rowgray}0.912 & \cellcolor{rowgray}0.014 & \cellcolor{rowgray}0.800 & \cellcolor{rowgray}0.825 \\
\cline{3-9}
 & & $HR_{Death} = 1.25,\ HR_{CHF} = 1.25,\ HR_{Shock} = 0.8$ & 0.626 & 0.018 & 0.913 & 0.014 & 0.547 & 0.572 \\
\cline{3-9}
 & & \cellcolor{rowgray}$HR_{Death} = 1.25,\ HR_{CHF} = 1.25,\ HR_{Shock} = 1$ & \cellcolor{rowgray}0.614 & \cellcolor{rowgray}0.017 & \cellcolor{rowgray}0.919 & \cellcolor{rowgray}0.014 & \cellcolor{rowgray}0.770 & \cellcolor{rowgray}0.791 \\
\cline{3-9}
\multirow{-27}{*}{2000} & \multirow{-27}{*}{0.5} & \cellcolor{rowgray}$HR_{Death} = 1.25,\ HR_{CHF} = 1.25,\ HR_{Shock} = 1.25$ & \cellcolor{rowgray}0.601 & \cellcolor{rowgray}0.023 & \cellcolor{rowgray}0.915 & \cellcolor{rowgray}0.013 & \cellcolor{rowgray}0.923 & \cellcolor{rowgray}0.938 \\
\hline
\end{tabular}%
}
\end{table}

\end{document}